\documentclass[12pt]{article}
\usepackage{amsmath,amssymb,amsthm}
\usepackage{graphicx}
\usepackage{booktabs}
\usepackage{multirow}
\usepackage{url}
\usepackage{hyperref}
\usepackage{natbib}
\usepackage{bm}
\usepackage{mathrsfs}
\usepackage{geometry}
\usepackage{algorithm}
\usepackage{algorithmicx}
\usepackage{algpseudocode}
\usepackage{longtable}
\usepackage{subcaption}
\usepackage{float}
\usepackage{caption}

\newtheorem{theorem}{Theorem}[section]
\newtheorem{lemma}[theorem]{Lemma}
\newtheorem{proposition}[theorem]{Proposition}

\newtheorem{remark}[theorem]{Remark}

\DeclareUnicodeCharacter{200B}{}

\makeatletter
\newenvironment{breakablealgorithm}
  {
   \begin{center}
     \refstepcounter{algorithm}%
     \hrule height.8pt depth0pt \kern2pt%
     \renewcommand{\caption}[2][\relax]{%
       {\raggedright\textbf{\fname@algorithm~\thealgorithm} ##2\par}%
       \ifx\relax##1\relax
         \addcontentsline{loa}{algorithm}{\protect\numberline{\thealgorithm}##2}%
       \else
         \addcontentsline{loa}{algorithm}{\protect\numberline{\thealgorithm}##1}%
       \fi
       \kern2pt\hrule\kern2pt
     }
  }
  {
     \kern2pt\hrule\relax%
   \end{center}
  }
\makeatother

\title{Implementing Oracle Multiple Testing via Highest Mixture Density Critical Region for Generalized $p$-values}

\author{
\begin{tabular}{c}
Junke Huang\textsuperscript{1,\dag} \quad Qinfeng Xu\textsuperscript{2,*,\dag} \\
\small \textsuperscript{1}School of Mathematical Sciences, Fudan University, \\ \small Shanghai, 200433, China \\
\small \textsuperscript{2}Department of Statistics and Data Science, School of Management, \\ \small Fudan University, Shanghai, 200433, China \\[0.5em] \small *Corresponding author: qfxu@fudan.edu.cn \\ \small Contributing author: 22300180063@m.fudan.edu.cn \\ \small \textsuperscript{\dag}These authors contributed equally to this work.
\end{tabular}
}
\date{\today}

\begin{document}

\maketitle

\begin{abstract}
This paper addresses large-scale multiple testing problems using generalized $p$-values as test statistics. Based on a two-component mixture model, we propose a method to implement the oracle multiple testing procedure via Highest Mixture Density (HMD) critical regions when both the null proportion $\pi_0$ and the alternative density are unknown. This approach relaxes the conventional restriction requiring a monotonically decreasing alternative density.

By coupling the Neyman--Pearson Lemma with a decomposition technique, we provide an alternative derivation of the oracle solution and establish its equivalence to an HMD critical region in generalized $p$-value settings. To address model unidentifiability, we introduce a \emph{weak alternative region} and a tuning parameter $c$ that reflects the conditional probability of a generalized $p$-value falling within this region under the alternative hypothesis. This formulation provides a method for estimating the null proportion, denoted by $\hat{\pi}_0(c)$. The oracle procedure is implemented by determining the HMD region through kernel density estimation of the mixture density at a prescribed marginal false discovery rate (mFDR) level $\alpha$.  As the number of hypotheses tends to infinity, the realized mFDR converges in probability to $\alpha \pi_0 / \pi_0(c)$.

Simulation studies demonstrate that the proposed method effectively controls the FDR. Compared with the Storey and Sun--Cai procedures, our approach yields higher power under nonmonotonic alternative densities and exhibits greater empirical stability under complex alternative structures. Application to the airway RNA-seq dataset further illustrates the practical utility of the proposed method.
\end{abstract}



\section{Introduction}

Multiple hypothesis testing is a cornerstone of modern statistical inference, particularly in high-dimensional settings where thousands or even millions of tests are conducted simultaneously. The seminal work of \cite{BH1995} introduced the concept of the False Discovery Rate (FDR) as a powerful alternative to the Family-Wise Error Rate (FWER), revolutionizing the field of large-scale statistical inference. 

While the Benjamini-Hochberg (BH) procedure provides a fundamental framework for FDR control, it tends to be conservative in many scenarios. This has motivated extensive subsequent research aimed at developing procedures that minimize the False Non-discovery Rate (FNR) or its variants such as the marginal false non-discovery rate (mFNR), while maintaining effective control over FDR or its variants such as marginal false discovery rate (mFDR). For a comprehensive review of these developments, one may refer to \cite{HGF2024}.

Consider simultaneously testing the null hypothesis $H_{0,i}$ against the respective alternative $H_{1,i}$ for $i=1,\dots,m$ based on summary statistics $T_1,\dots,T_m$. The following mixture density is commonly used in the literature to model the marginal distribution of $T_i$ for $i=1,\dots,m$:
\begin{equation}\label{eq:mixturedensity}
	g(t) = \pi_0 f_0(t) + (1 - \pi_0) f_1(t),\quad t\in\mathscr{T},
\end{equation}
where $\mathscr{T}$ is the support of $g(t)$, $\pi_0$ often referred to as the \emph{true null proportion} is the probability that the null hypothesis $H_{0,i}$ is true, and
\begin{equation}\label{eq:conditionaldensity}
f_0(t)=f(t|H_{0,i}) \quad \text{and}\quad f_1(t)=f(t|H_{1,i}) 
\end{equation}
are the conditional densities of $T_i$. 

Based on this mixture model, and assuming that the null density $f_0(t)$, the alternative density $f_1(t)$, and the true null proportion $\pi_0$​ are all known, \cite{SC2007Oracle} derived an \emph{oracle procedure} that minimizes the marginal False Non-discovery Rate (mFNR) subject to the constraint that the marginal False Discovery Rate (mFDR) does not exceed a target level $\alpha$: 
\begin{equation}\label{eq:oracleprocedure}
	\text{reject}\ \  H_{0,i}\ \ \text{when}\ \ \frac{1-\pi_0}{\pi_0} \frac{f _1(T_i)}{f_0(T_i)}\geq \lambda_{\alpha},
\end{equation}
where the critical value $\lambda_{\alpha}$ is the minimum value satisfying $\text{mFDR}\leq\alpha$. If the likelihood ratio $f_1(t)/f_0(t)$ is monotonically decreasing in $t$, the oracle procedure reduces to:
$$
	\text{reject}\ \  H_{0,i}\ \  \text{when}\ \ T_i\leq t_{\pi_0,\alpha}, 
$$
where $ t_{\pi_0,\alpha}$ is the maximum threshold satisfying $\text{mFDR}\leq\alpha$.

Multiple testing procedures based on $p$-values $P_1,\dots,P_m$ are widely applicable and widely accepted by practitioners, typically taking the form: 
$$
\text{reject}\ \ H_{0,i}\ \ \text{when}\ \ P_i\leq p^*.
$$
\cite{GW2002} proved that if $P_i|H_{0,i}\sim U(0,1)$ and the conditional distribution function of $P_i |H_{1,i}$ is concave (i.e., the alternative density $f _1(t)$ is monotonically decreasing), then, ignoring terms of order $O(m^{-1/2})$, this procedure is the oracle solution that minimizes FNR subject to $\text{FDR}\leq\alpha$, with $p^*$ being the maximum threshold satisfying the FDR constraint. \cite{SC2007Oracle} further noted that the monotone decrease of the likelihood ratio $f_1(t)/f_0(t)$ follows from these conditions, rendering the $P_i \leq p^*$ rule a special case of their oracle solution. In cases where $f_1(t)$ and $\pi_0$ are unknown but $f_1(t)$ is assumed to be monotonically decreasing, the implementation of such $p$-value-based oracle procedure has been extensively discussed. The key lies in estimating the null proportion $\pi_0$ and the threshold $p^*$ for a given $\alpha$. The most popular approach, proposed by \cite{Storey2002direct} and \cite{StoreyTS2004}, estimates $\pi_0$ by
\begin{equation}\label{eq:pi0_lambda}
\hat\pi_0(\lambda)=\frac {\sum_{i=1}^m I(P_i\geq\lambda)}{m(1-\lambda)}
\end{equation}
and determines the threshold $p^*$ by
$$
	\hat p^*=\sup\left\{t\in(0,1-\lambda]:\ \frac{\hat\pi_0(\lambda)\cdot mt}{\sum_{i=1}^m I(P_i\leq t)}\leq\alpha \right\}.
$$
They proved that this threshold asymptotically controls the FDR at the target level. Various studies have addressed the choice of $\lambda$, with the bootstrapping method of \cite{Storey2002direct} being a common choice.

However, the conventional assumption that $f_1(t)$ is monotonically decreasing overlooks a critical question: does a smaller $p$-value necessarily imply stronger evidence in favor of the alternative? The answer is not always affirmative. As demonstrated by \cite{CSK2013} and \cite{TCS2021}, it is not uncommon for the alternative density of $p$-values to be non-decreasing, multimodal, or have a peak away from zero. When $f_1(t)$ is non-decreasing, the $P_i \leq p^*$ rule is often no longer oracle, as pointed out by \cite{CSK2013}. Furthermore, there is limited literature on how to implement the \cite{SC2007Oracle} oracle procedure when both $f_1(t)$ and $\pi_0$ are unknown in such non-decreasing settings.

This paper investigates methods to implement the \cite{SC2007Oracle} oracle procedure based on $p$-values without requiring $f_1(t)$ to be monotonically decreasing and assuming $f_1(t)$ and $\pi_0$ are unknown. Specifically, we assume each summary statistic $P_i$ is distributed on $[0,1]$ having the mixture density in \eqref{eq:mixturedensity} with $P_i|H_{0,i} \sim U(0,1)$. We refer to such statistics as \emph{generalized $p$-values}. Since any statistic $T_i$ with a known, strictly increasing and continuous null distribution function $F_0(\cdot)$ can be transformed into $F_0(T_i)$ without loss of information, and $F_0(T_i)$ is a generalized $p$-value, our approach possesses broad applicability. 

For generalized $p$-values, the marginal density of each $P_i$ is the following mixture
\begin{equation}\label{eq:pvaluemixture}
	g(t) = (1-\pi_0)f_1(t) + \pi_0,\quad t\in(0,1),
\end{equation}
and the likelihood ratio $f_1(t)/f_0(t) = f_1(t)$ shares the same monotonicity as $g(t)$. Thus, the critical region of the oracle procedure in \eqref{eq:oracleprocedure} turns into:
\begin{equation}
\left\{ t\in[0,1]: \frac{1-\pi_0}{\pi_0}f_1(t) \geq \lambda_{\alpha}\right\} = \left\{t \in[0,1]: g(t) \geq y^*\right\} := \mathcal{I}(y^*),
\end{equation}
where $y^*=(1+\lambda_{\alpha})\pi_0$. This indicates that the critical region of the oracle procedure is the \emph{Highest Mixture Density} (HMD) region $\mathcal{I}(y^*)$. Obviously, when $f_1(t)$ is monotonically decreasing, $\mathcal{I}(y^*)$ reverts to the interval $[0, p^*]$.

To identify the HMD region $\mathcal{I}(y^*)$ under unknown parameters, one must estimate $g(t)$ and $\pi_0$. While $g(t)$ can be estimated via a kernel density method, estimating $\pi_0$ solely from observed values suffers from identifiability issues. Storey’s estimator $\hat\pi_0(\lambda)$ circumvents this by assuming $f_1(t)=0$ for $t \in [\lambda, 1]$, an assumption that is intuitively inappropriate when $f_1(t)$ is non-decreasing. Instead, we propose an alternative strategy: for a fixed $y \leq 1$, we define the set 
\begin{equation}\label{eq:Wy}
	\mathcal{W}_y = \{t \in [0,1]: g(t) \leq y\}
\end{equation}
as the ``\emph{weak alternative region}''. Based on prior information or subjective assessment, we specify the conditional probability that an alternative $P_i$ falls into $\mathcal{W}_y$ as $c$. Combining a uniformly consistent estimator $\hat{g}(t)$ of $g(t)$ and $c$, we resolve the identifiability problem, thus providing the estimator $\hat\pi_0(c)$ for $\pi_0$ and the estimator $\widehat{\mathcal{I}}(\hat y^*)$ for the HMD critical region $\mathcal{I}(y^*)$.

Our strategy of estimating $\pi_0$ via a specified $c$ offers distinct advantages over Storey’s $\lambda$-based approach. It allows for the integration of diverse information to set $c$ rather than simply assuming it to be zero. In the absence of sufficient information, $c$ can serve as a \emph{tuning parameter} to balance between conservative and aggressive strategies: setting $c=0$ yields the largest estimate of $\pi_0$ and the most conservative test, while setting it to its upper bound yields the estimate of $\pi_0$ as 0 and the most aggressive test. 

We further establish the asymptotic properties of $\hat\pi_0(c)$ and $\widehat{\mathcal{I}}(\hat{y}^*)$ as $m \to \infty$, proving that the realized mFDR converges to a target-adjusted limit governed by the tuning parameter $c$. Our findings indicate that asymptotic control of the mFDR is guaranteed provided that $c$ does not exceed its true value. Finally, the empirical performance of the HMD procedure is evaluated against Storey’s approach and Sun and Cai's (2007) adaptive $z$-value-based procedure through extensive simulations under diverse alternative density scenarios and applications to the {\bf airway} RNA-seq dataset.

The remainder of this paper is organized as follows. In Section 2, we restate the oracle procedure of \cite{SC2007Oracle} and provide an alternative proof, introducing the concepts of the weak alternative region, the tuning parameter $c$ and the HMD region. In Section 3, we describe the estimation of the weak alternative region $\mathcal{W}_y$, the null proportion $\pi_0$, and the HMD critical region $\mathcal{I}(y^*)$, and establish their asymptotic properties. In Section 4, we outline the algorithm to implement the HMD procedure and evaluate the procedure performance via simulations and applications to a real dataset. In Section 5, we conclude the paper with a discussion. Technical proofs are provided in the Appendix.

\section{The Oracle Procedure and Highest Mixture Density Critical Region}\label{sec:optimalMT}

In this section, we first restate the oracle procedure for multiple testing established by \cite{SC2007Oracle}, which minimizes mFNR subject to $\text{mFDR}\leq\alpha$. We then apply it to the generalized $p$-value-based case, demonstrating that the oracle procedure is equivalent to using the region with the highest mixture density as the critical region. Furthermore, we introduce a tuning parameter $c$ to address the unidentifiable problem inherent in estimating model parameters.

\subsection{The Oracle Procedure for Multiple Testing}\label{sec:MTframework}

Consider multiple testing based on summary statistics $T_1,\dots,T_m$. Let $\delta_i$ be the binary outcome of testing $H_{0,i}$, where $\delta_i=1$ indicates rejection of the null and $\delta_i=0$ indicates acceptance. To allow for a general testing procedure including randomization, we use a critical function $\varphi: \mathscr{T}\to[0,1]$ to represent the procedure. Given $T_i$, $\varphi(T_i)=\mathbb{P}(\delta_i=1|T_i)$ represents the probability of rejecting $H_{0,i}$. If $\varphi(T_i)\in\{1,0\}$, $\delta_i$ is a non-randomized outcome, otherwise $0<\varphi(T_i)<1$ and $\delta_i\sim \text{Bernoulli}(\varphi(T_i))$ is randomized.

\cite{SC2007Oracle} evaluated procedure performance using mFDR and mFNR. Another standard evaluation metric is the marginal Average Power (mAP). Under the assumption that the summary statistics $T_i$ are i.i.d. with the marginal density specified in \eqref{eq:mixturedensity}, these metrics for a procedure with critical function $\varphi$ take the following explicit forms:
\begin{align}
\mathrm{mFDR(\varphi)} &= \frac {E\left[\sum_{i=1}^m \delta_i I(H_{0,i})\right]}{E\left[\sum_{i=1}^m \delta_i \right] }
= \frac{\pi_0 D_0(\varphi)}{G(\varphi)}=\left[ 1+ \frac{1-\pi_0}{\pi_0}\frac{D_1(\varphi)}{D_0(\varphi)}\right]^{-1}, \label{eq:mFDR} \\
\mathrm{mFNR(\varphi)} &= \frac {E\left[\sum_{i=1}^m (1-\delta_i) I(H_{1,i})\right]}{E\left[\sum_{i=1}^m (1-\delta_i)\right]}
= \frac{(1-\pi_0)(1- D_1(\varphi))}{1-G(\varphi)} \nonumber\\ 
&=\left[ 1+ \frac{\pi_0}{1-\pi_0}\frac{1-D_0(\varphi)}{1-D_1(\varphi)}\right]^{-1}, \label{eq:mFNR} \\
\mathrm{mAP(\varphi)} &= \frac {E\left[\sum_{i=1}^m \delta_i I(H_{1,i})\right]}{E\left[\sum_{i=1}^m I(H_{1,i})\right] } = D_1(\varphi), \label{eq:mAP}
\end{align}
where $I(H_{0,i})$ and $I(H_{1,i})$ are the indicators for the true null and alternative hypotheses, respectively. The term
$$D_j(\varphi)=E[\varphi(T_i)|H_{j,i}]=\int_{\mathscr{T}} \varphi(t) f_j(t)\,d\mu(t), \quad\text{for}\ j\in\{0,1\}
$$
represents the Type I error rate ($j=0$) and the power ($j=1$) of the test function $\varphi$ for a single hypothesis. Additionally,
$$
G(\varphi) = \pi_0 D_0(\varphi) + (1 - \pi_0)D_1(\varphi)
$$
denotes the marginal probability of rejection, and $\mu(\cdot)$ denotes the Lebesgue measure.

\begin{proposition}[Sun and Cai's (2007) Oracle Procedure]\label{thm:oraclesolution} Consider simultaneously testing the null hypotheses $H_{0,1},\dots,H_{0,m}$ based on summary statistics $T_1,\dots,T_m$. Suppose each $T_i$ has the marginal density \eqref{eq:mixturedensity} and conditional densities \eqref{eq:conditionaldensity}, where $\pi_0$, $f_0(t)$ and $f_1(t)$ are known, the procedure that minimizes $\text{mFNR}(\varphi)$ subject to $\text{mFDR}(\varphi)\leq\alpha$ for a given level $\alpha\in [0,1]$ is:
\begin{equation}\label{eq:oraclesolution}
\varphi^*(t) = \left\{ \begin{array}{ll}
 1, &\text{when } f_1(t)> kf_0(t),\\ \gamma, &\text{when } f_1(t)= kf_0(t),\\ 0, &\text{otherwise.}
\end{array}\right.
\end{equation}
where $k\in [0,\infty]$ and $\gamma\in[0,1]$. This procedure also maximizes $\text{mAP}(\varphi)$ subject to $\text{mFDR}(\varphi)\leq\alpha$.
\end{proposition}

Proposition \ref{thm:oraclesolution} can be derived using a decomposition technique. First, consider the sub-problem of maximizing power for a fixed size $u \in [0,1]$:
\begin{equation}\label{eq:subproblem}
\max_{\varphi} \ D_1(\varphi) \quad \text{subject to} \quad D_0(\varphi) = u.
\end{equation}
By the Neyman-Pearson Lemma (refer to \cite{LR2005}), the solution is the likelihood ratio test:
\begin{equation}\label{eq:solution_NP}
\varphi^*_u(t) = \left\{ \begin{array}{ll}
 1, &\text{if } f_1(t) > k_u f_0(t),\\ 
 \gamma_u, &\text{if } f_1(t) = k_u f_0(t),\\ 
 0, &\text{if } f_1(t) < k_u f_0(t),
\end{array}\right.
\end{equation}
where $k_u \in [0, \infty]$ and $\gamma_u \in [0,1]$ are constants ensuring the size constraint is met. It is easy to see that $k_u$ is a non-increasing function of $u$. And $k_u=\infty$ when $u=0$, and $k_u=0$ when $u=1$, where $0\cdot\infty=0$ by convention. 

Second, prove the monotonicities in the following lemma. 

\begin{lemma}[Monotonicity] \label{lemma:monotonicity}
For $u\in[0,1]$ and the solution $\varphi^*_u$ to \eqref{eq:subproblem} given in \eqref{eq:solution_NP}, we have
\begin{enumerate}
\item[1)] $D_1(\varphi^*_u)$ is non-decreasing in $u$;
\item[2)] The ratio $D_1(\varphi^*_u)/u$ is non-increasing in $u$;
\item[3)] The ratio $[1-D_1(\varphi^*_u)]/(1-u)$ is non-increasing in $u$.
\end{enumerate}
\end{lemma}

Lemma~\ref{lemma:monotonicity} provides a geometric insight into the solution to problem \eqref{eq:subproblem}. The function $D_1^*(u):=D_1(\varphi^*_u)$ describes the optimal Receiver Operating Characteristic (ROC) curve. Geometrically, $D_1^*(u)/u$ represents the slope of the secant line from the origin $(0,0)$ to the point $(u, D_1^*(u))$ on the ROC curve, and the ratio $(1-D_1^*(u))/(1-u)$ represents the slope of the secant line from $(u, D_1^*(u))$ to $(1,1)$. The non-increasing of these two slopes implies the concavity of the function $D_1^*(u)$.

Finally, applying \eqref{eq:mFDR}, the constraint $\text{mFDR}(\varphi) \leq \alpha$ can be reformulated as:
$$
\frac{D_1(\varphi)}{D_0(\varphi)} \geq \frac{1-\alpha}{\alpha} \frac{\pi_0}{1-\pi_0} := \lambda_{\alpha,\pi_0}.
$$
According to \eqref{eq:mFNR}, minimizing $\text{mFNR}(\varphi)$ is equivalent to minimizing $[1-D_1(\varphi)]/[1-D_0(\varphi)]$; and according to \eqref{eq:mAP}, maximizing mAP is equivalent to maximizing $D_1(\varphi)$. By employing the decomposition technique and the solution to the sub-problem \eqref{eq:subproblem}, we can transform the optimization problem in Proposition~\ref{thm:oraclesolution} into:
$$\min_{u \in [0,1]} \frac{1-D_1(\varphi^*_u)}{1-u} \quad \text{or} \quad \max_{u \in [0,1]} D_1(\varphi^*_u)\quad \text{subject to } D_1(\varphi^*_u)/u \geq \lambda_{\alpha,\pi_0}.
$$
By the monotonicities in Lemma \ref{lemma:monotonicity}, the optimal solution is:
$$u^* = \max \{ u \in [0,1] : D_1(\varphi^*_u)/u \geq \lambda_{\alpha,\pi_0} \}.
$$
Consequently, the critical function $\varphi^*_{u^*}(t)$ corresponding to $u^*$ in \eqref{eq:solution_NP} constitutes the solution \eqref{eq:oraclesolution} with $k = k_{u^*}$ and $\gamma = \gamma_{u^*}$.

\subsection{Highest Mixture Density Critical Region}\label{sec:HMD}

Now consider implementing the oracle multiple testing procedure established in Proposition~\ref{thm:oraclesolution} based on generalized $p$-value statistics $P_1,\dots,P_m$. In addition to the fundamental properties of generalized $p$-values defined in Section 1, we also need the following technical assumptions:
\begin{enumerate}
\item [A1)] The alternative density $f_1(t)$ is continuously differentiable on $[0,1]$, which implies that the mixture density $g(t)\in C^1[0,1]$, too.
\item [A2)] The likelihood ratio $f_1(P_i)/1$ has no atoms under $H_{0,i}$; that is, $\int_{\mathscr{T}} I( f_1(t)=y) d\mu(t)=0$ for all $y>0$. This implies $\int_{[0,1]} I(g(t)=y) d\mu(t)=0$ for all $y>\pi_0$, thereby allowing us to disregard randomization in the testing procedure.
\end{enumerate}

From the density of $P_i$ in Equation \eqref{eq:pvaluemixture}, it follows that $ f_1(t) = \frac {g(t)-\pi_0}{1-\pi_0}$. Combined with Assumption A2), it can be seen that the oracle critical function in Proposition~\ref{thm:oraclesolution} is non-randomized and takes the form
$$
\varphi^*(t) = I(f_1(t)\geq k) = I(g(t)\geq k(1-\pi_0)+\pi_0),
$$
where $I(\cdot)$ is the indicator function. Obviously, the indicator function $I(g(t)\geq y)=1$ if and only if $t$ lies within the following \emph{Highest Mixture Density} (HMD) region:
\begin{equation}\label{eq:Iy}
\mathcal{I}(y)=\{t\in[0,1]: g(t)\geq y\}.
\end{equation}
From \eqref{eq:mFDR} and Lemma~\ref{lemma:monotonicity}, we know that the oracle critical function $\varphi^*(t)$ for a given mFDR level $\alpha$ is equivalent to the HMD critical region $\mathcal{I}(y^*)$ with the oracle threshold 
\begin{equation}\label{eq:oraclethreshold}
 y^*=\min\left\{y\in[0,\infty]: \frac {G(\mathcal{I}(y))} {\mu(\mathcal{I}(y))}\geq \frac{\pi_0}{\alpha} \right\},
\end{equation}
where 
$$ G(\mathcal{I}(y)) = \int_{\mathcal{I}(y)} [\pi_0+(1-\pi_0)f_1(t)]d\mu(t) =\pi_0\mu(\mathcal{I}(y))+(1-\pi_0)D_1(\mathcal{I}(y))
$$
is the marginal probability of $P_i$ falling into $\mathcal{I}(y)$, while $D_1(\mathcal{I}(y))$ and $\mu(\mathcal{I}(y))$ represent the conditional probability of $P_i$ falling into $\mathcal{I}(y)$ under the alternative hypothesis and the null hypothesis, respectively.  And $\mu(\cdot)$ represents the Lebesgue measure. Clearly, if $f_1(t)$ strictly decreases on $[0,1]$, the HMD critical region $\mathcal{I}(y^*)$ takes the commonly used form $[0,p^*]$, where $y^*=\pi_0+(1-\pi_0)f_1(p^*)$.

\subsection{Unidentifiability Challenge and Tuning Parameter}

When $f_1(t)$ and $\pi_0$ are unknown, determining the oracle threshold $y^*$ requires simultaneously estimating these two parameters. This presents a fundamental challenge: the unidentifiability of the mixture model \eqref{eq:pvaluemixture}, where different $(\pi_0, f_1(t))$ pairs can yield the same $g(t)$. Although the mixture density $g(t)$ can be consistently estimated from $P_1,\dots,P_m$, it is impossible to distinguish which $(\pi_0,f_1(t))$ pair it is generated from without any additional information.

The basic approach to addressing the challenge is to first estimate $\pi_0$ using additional assumptions or information. In cases where $f_1(t)$ decreases, typical methods include the tail-based estimation proposed by \cite{Storey2002direct} whose estimator $\hat\pi_0(\lambda)$ is shown in \eqref{eq:pi0_lambda}, as well as shape-constrained estimations (e.g., Genovese \& Wasserman, 2004; Koenker \& Mizera, 2014). 

Without assuming decreasing $f_1(t)$, we address this by introducing a \emph{tuning parameter} $c$, representing the user's comprehensive assessment on $D_1(\mathcal{W}_y)=\int_{\mathcal{W}_y} f_1(t)dt$, the conditional probability of $P_i$ falling into the \emph{weak alternative region} $\mathcal{W}_y$ defined in \eqref{eq:Wy} under the alternative hypothesis. Since $\mathcal{W}_y$ is determined by a fixed $y\leq 1$, the likelihood ratio in $\mathcal{W}_y$ is 
$$\frac{f_1(t)}{1}=\frac{g(t)-\pi_0}{1-\pi_0}\leq \frac{y-\pi_0}{1-\pi_0}\leq 1.
$$
From a purely mathematical perspective, any $y$ not exceeding 1 is reasonable, but we believe it can also be determined based on the specific application context. 

Following the mixture density \eqref{eq:pvaluemixture}, the marginal probability of $P_i$ falling within $\mathcal{W}_y$ is given by:
\begin{equation}\label{eq:GWy}
G(\mathcal{W}_y) = \int_{\mathcal{W}_y} [\pi_0 + (1-\pi_0)f_1(t)] \, dt = \pi_0 \mu(\mathcal{W}_y) + (1-\pi_0) D_1(\mathcal{W}_y).
\end{equation}
For a fixed $G(\mathcal{W}_y)$, $\pi_0$ and $D_1(\mathcal{W}_y)$ share a monotonically decreasing relationship with
\begin{equation}\label{eq:D1WyUpbound}
D_1(\mathcal{W}_y) \in [0, G(\mathcal{W}_y)].
\end{equation}
Although $G(\mathcal{W}_y)$ and $\mu(\mathcal{W}_y)$ can be well-estimated from $P_1,\dots,P_m$, distinguishing between $\pi_0$ and $D_1(\mathcal{W}_y)$ inherently requires additional information. A reasonable approach is to allow the user to select a value $c$ as an assessment of $D_1(\mathcal{W}_y)$ based on all available prior knowledge, and then determine $\pi_0$ by
\begin{equation}\label{eq:pi0c}
\pi_0(c) = \frac{G(\mathcal{W}_y) - c}{\mu(\mathcal{W}_y) - c}.
\end{equation}
Obviously, setting $c=0$ yields the largest $\pi_0=G(\mathcal{W}_y)/\mu(\mathcal{W}_y)$ while setting $c$ to its upper bound $G(\mathcal{W}_y)$ yields the smallest $\pi_0=0$. In the absence of prior information, $c$ can simply serve as a \emph{tuning parameter}, enabling users to adjust the testing procedure between a conservative and a more aggressive stance. Setting a larger value for $c$ results in a smaller estimate for $\pi_0$, thereby yielding a more aggressive procedure; conversely, the resulting procedure is more conservative.

Additionally, it follows from the mixture density \eqref{eq:pvaluemixture} that $\pi_0$ has a natural upper bound $\min_{t \in [0,1]} g(t)$. In practice, estimations for this natural upper bound often lack robustness; consequently, it should primarily serve as a reference rather than a definitive constraint. If users have prior knowledge regarding $\pi_0$, they may also assess $\pi_0$ directly by incorporating their knowledge with the estimated plausible range. Once $\pi_0$ is determined, the identifiability issue is resolved.

\paragraph{A special weak alternative region.} 
The weak alternative region with $y = 1$, $\mathcal{W}_1$, is a special case, since for any $\pi_0\in (0,1)$ 
\[
\mathcal{W}_1 = \{ t \in [0,1] : g(t) \le 1 \} = \{ t \in [0,1] : f_1(t) \le 1 \},
\]
which depends only on the alternative density $f_1$ and is completely independent of the true null proportion $\pi_0$. However, $\mathcal{W}_y$ depends on $\pi_0$ when $y<1$.

This $\pi_0$-invariance property makes $\mathcal{W}_1$ particularly attractive in practice. Consider a sequence of multiple testing problems in which the null and alternative distributions remain stable, while the true null proportion $\pi_0$ varies across experiments. Such situations frequently arise in large-scale studies conducted under comparable experimental platforms but with different signal sparsity levels. Because $D_1(\mathcal{W}_1)$ depends only on $f_1(t)$ and not on $\pi_0$, its prior information can be transferred across experiments to determine the tuning parameter $c$. However, $D_1(\mathcal{W}_y)$ with $y<1$ depends on both $f_1(t)$ and $\pi_0$, and its prior information is not universal across experiments where $\pi_0$ varies. Accordingly, in the simulation studies presented later in this paper, we specify $\mathcal{W}_1$ as the weak alternative region.

\section{Estimation of the HMD Critical Region}\label{sec:implementation}

The implementation of the generalized $p$-value-based oracle procedure involves several key components: estimating the mixture density $g(t)$, estimating $\pi_0$ with the aid of the tuning parameter $c$, estimating the oracle HMD threshold $y^*$ for a prescribed mFDR level $\alpha$ and finally, determining the HMD critical region. This section discusses the specific execution of each stage and examines their corresponding theoretical properties. For the sake of simplicity, we assume $P_1,\dots,P_m$ are mutually independent. However, the results presented later are expected to be generalizable to situations where they have a certain degree of dependence.

\subsection{Estimation of $g(t)$, $\mathcal{W}_y$ and $\mathcal{I}(y)$ }

Identifying the weak alternative region $\mathcal{W}_y$ to estimate $\pi_0$ (facilitated by the tuning parameter $c$) and determining the HMD region $\mathcal{I}(y)$ for a given threshold $y$ constitute the pivotal steps in implementing the oracle procedure. Both tasks fundamentally rely on finding the roots of the equation:
\begin{equation}\label{eq:ghatequation}
\hat{g}(t) = y,
\end{equation}
where $\hat{g}(t)$ is the estimated mixture density. Consequently, obtaining an accurate and smooth estimate of $g(t)$ is of paramount importance. 

Given that the support of $g(t)$ lies within the unit interval $[0,1]$, we recommend using the following \emph{Beta kernel estimator} as $\hat{g}(t)$:
\begin{equation}\label{eq:beta_kde}
\hat g_{\mathrm{B}}(t) = \frac{1}{m}\sum_{i=1}^m \mathrm{Beta}\left(P_i; \frac{t}{h}+1, \frac{1-t}{h}+1\right), \quad t \in [0,1],
\end{equation}
where $\mathrm{Beta}(u; a, b)$ denotes the probability density function of the Beta distribution with shape parameters $a$ and $b$, evaluated at $u\in[0,1]$, and $h>0$ denotes the bandwidth (smoothing parameter). This is the Beta kernel estimator of \cite{Chen1999Beta}, in which the shape parameters of the kernel depend on the evaluation point $t$ rather than on the observations. In addition to naturally respecting the compact support $[0,1]$, Beta kernels often exhibit superior performance at the boundaries, typically providing more stable estimates as $t$ approaches $0$ or $1$. The bandwidth $h$ can be chosen via cross-validation or specific plug-in rules. For this estimator, the bias is of order $h$ and, at interior points, the variance is of order $m^{-1}h^{-1/2}$, so the bandwidth minimizing the mean integrated squared error is of order $h\asymp m^{-2/5}$, which yields the convergence rate $m^{-4/5}$ \citep{Chen1999Beta}. Here $h$ plays the role of a squared bandwidth, since at interior points each Beta kernel has a standard deviation of order $\sqrt{h}$.

The following \emph{boundary-corrected Gaussian kernel estimator} serves as a viable alternative:
\begin{equation}\label{eq:gaussian_reflection_kde}
\hat g_{\mathrm{G}}(t) = \frac{1}{mh}\sum_{i=1}^m \left [ \phi\left(\frac{t-P_i}{h}\right) + \phi\left(\frac{t+P_i}{h}\right) + \phi\left(\frac{t-(2-P_i)}{h}\right) \right ], \quad t \in [0,1],
\end{equation}
where $\phi(\cdot)$ denotes the standard normal density and $h > 0$ represents the bandwidth. The second and third terms of the estimator correspond to reflection terms at the boundaries $0$ and $1$, respectively; they are designed to mitigate boundary bias while preserving smoothness over $[0,1]$. The bandwidth $h$ may be selected using rules of thumb (such as Silverman’s rule) or cross-validation, and the optimal bandwidth is of order $h\asymp m^{-1/5}$.

By substituting $g(t)$ with $\hat g(t)$ in \eqref{eq:Wy} and \eqref{eq:Iy}, we obtain the estimators for the weak alternative region $\mathcal{W}_y$ and the HMD region $\mathcal{I}(y)$, respectively:
\begin{align}
\widehat{\mathcal{W}}_y &= \{t \in [0,1] : \hat g(t) \leq y\}, \label{eq:hatWy} \\
\widehat{\mathcal{I}}(y) &=\{t \in [0,1] : \hat g(t) \geq y\} \label{eq:hatIy}.
\end{align}
Because $\hat g(t)$ is smooth, $\widehat{\mathcal W}_y$ and $\widehat{\mathcal{I}}(y)$ should each be a finite union of disjoint subintervals in $[0,1]$, the endpoints of which are determined by the roots of Equation \eqref{eq:ghatequation}. Clearly, $\mu(\widehat{\mathcal W}_y)$ and $\mu(\widehat{\mathcal I}(y))$ are the lengths of these regions, respectively; they can be calculated directly rather than estimated.

The following theorem establishes that the uniform consistency of $\hat{g}(t)$ as an estimator of $g(t)$ directly implies the consistency of $\widehat{\mathcal{W}}_y$ and $\widehat{\mathcal{I}}(y)$ with respect to their theoretical counterparts. Both the Beta kernel estimator and the boundary-corrected Gaussian kernel estimator possess uniform consistency.

\begin{theorem}[Consistency of the estimators for weak-alternative and HMD regions]\label{thm:regionconsistency}
Suppose that $P_1,\dots,P_m$ are independent and identically distributed with marginal density $g(t)$ which satisfies Assumption A1) and A2) in Section~\ref{sec:HMD}. Let $\hat g(t)$ be a kernel estimator of $g(t)$ with bandwidth $h_m$ satisfying
\[
h_m\to0 \quad\text{and}\quad \frac{\log m}{m h_m}\to0, \quad\text{as } m\to\infty .
\]
Then for any given $y>\pi_0$, $\widehat{\mathcal W}_y$ is consistent for $\mathcal{W}_y$ and $\widehat{\mathcal I}(y)$ is consistent for $\mathcal{I}(y)$, in the sense that
\[
\mu(\mathcal{W}_y\triangle \widehat{\mathcal W}_y) \xrightarrow{p} 0 \quad \text{and}\quad
\mu(\mathcal{I}(y)\triangle \widehat{\mathcal I}(y))\xrightarrow{p} 0
\]
as $m\to\infty$, where $\mu(\cdot)$ denotes the Lebesgue measure, and $\triangle$ is the symmetric difference operator, i.e., $A\triangle B=(A\setminus B)\cup(B\setminus A)$.
\end{theorem}

\subsection{Estimation of $\pi_0$}

Given the estimated weak alternative region $\widehat{\mathcal W}_y$ for a given $y\in(0,1]$ and a specified tuning parameter $c$, an estimator for $\pi_0$ can be derived by substituting the theoretical quantities $G({\mathcal W}_y)$ and $\mu({\mathcal W}_y)$ in \eqref{eq:pi0c} with their respective estimators, $\widehat{G}(\widehat{\mathcal W}_y)$ and $\mu(\widehat{\mathcal W}_y)$:
\begin{equation}\label{eq:hatpi0c}
\hat\pi_0(c) = \frac {\widehat G(\widehat{\mathcal W}_y) -c}{\mu(\widehat{\mathcal W}_y)-c}.
\end{equation}
In accordance with \eqref{eq:D1WyUpbound}, the tuning parameter $c$ should be restricted to the interval $[0, \widehat G(\widehat{\mathcal W}_y)]$. 

For any measurable region $A\subset [0,1]$, the probability $G(A)$ can be estimated by the integral estimator
\begin{equation}\label{eq:hatG_integral}
\widehat G_1(A) = \int_{A}\hat g(t)dt,
\end{equation}
or by the empirical estimator
\begin{equation}\label{eq:hatG_empirical}
\widehat G_2(A) = \frac 1 m \sum_{i=1}^m I(P_i\in A)
\end{equation}
which represents the proportion of generalized $p$-values $P_1,\dots,P_m$ falling within $A$. While both estimators yield similar asymptotic properties, we recommend $\widehat G_2(A)$ for its computational efficiency and avoidance of numerical integration errors. 

The following theorem shows that $\hat{\pi}_0(c)$ is consistent for $\pi_0(c)$. Note that an asymptotic bias relative to the true null proportion $\pi_0$ persists as long as the tuning parameter $c$ does not coincide with the actual conditional probability $D_1(\mathcal{W}_y)$.

\begin{theorem}[Consistency of $\hat\pi_0(c)$]\label{thm:hatpi0consistency}
Suppose that the conditions of Theorem~\ref{thm:regionconsistency} hold. If $\widehat G(\widehat{\mathcal W}_y)$ in \eqref{eq:hatpi0c} is defined either by the integral estimator $\widehat G_1(\widehat{\mathcal W}_y)$ in \eqref{eq:hatG_integral} or by the empirical one $\widehat G_2(\widehat{\mathcal W}_y)$ in \eqref{eq:hatG_empirical}, then for any $y>\pi_0$
$$ \hat{\pi}_0(c) \xrightarrow{p} \pi_0(c) \quad \text{as } m \to \infty.
$$
\end{theorem}

\subsection{Estimation of the Oracle Threshold and Critical Region}

The final and most crucial step in implementing the oracle procedure is the estimation of the threshold $y^*$ defined in \eqref{eq:oraclethreshold}, which in turn determines the HMD critical region $\mathcal{I}(y^*)$. As specified in \eqref{eq:Iy}, the HMD region $\mathcal{I}(y)$ expands as $y$ decreases, leading to a corresponding increase in both $G(\mathcal{I}(y))$ and $\mu(\mathcal{I}(y))$. Furthermore, Lemma~\ref{lemma:monotonicity} implies that the ratio $G(\mathcal{I}(y))/\mu(\mathcal{I}(y))$ is a monotonically non-decreasing function of $y$. Specifically, the ratio attains its minimum value of 1 at $y=0$, and reaches its maximum value $y_{\max}$ at $y=y_{\max}$, where $y_{\max}=\max_{t\in[0,1]} g(t)$. Consequently, if $\pi_0/\alpha\leq 1$, then $y^*=0$; if $\pi_0/\alpha> y_{\max}$, then $y^*=\infty$; for the intermediate case where $1 <\pi_0/\alpha \leq y_{\max}$, $y^*$ is the unique solution to
$$
 \frac {G(\mathcal{I}(y))}{\mu(\mathcal{I}(y))}=\frac {\pi_0}{\alpha}.
$$

In practice, $y_{\max}$ is estimated by $\hat y_{\max} =\max_{t\in [0,1]} \hat g(t)$, and $\pi_0$ by $\hat\pi_0(c)$. For $1 < \hat\pi_0(c)/\alpha \leq \hat y_{\max}$, the oracle threshold $y^*$ is estimated by the solution $\hat y^\ast_m$ to the following equation:
\begin{equation}\label{eq:ystarequation}
 \frac {\widehat G(\widehat{\mathcal I}(y))}{\mu(\widehat{\mathcal I}(y))}=\frac {\hat\pi_0(c)}{\alpha}.
\end{equation}
Similar to $\widehat G(\widehat{\mathcal W}_y)$, $\widehat G(\widehat{\mathcal I}(y))$ can be implemented using either the integral estimator $\widehat G_1(\widehat{\mathcal I}(y))$ in \eqref{eq:hatG_integral} or the empirical estimator $\widehat G_2(\widehat{\mathcal I}(y))$ in \eqref{eq:hatG_empirical}.

 The estimated HMD critical region is then given by $\widehat{\mathcal I}(\hat y^*_m)$. According to \eqref{eq:mFDR}, the realized mFDR of this procedure is:
\begin{equation}\label{eq:alphareal}
\alpha_{\text{real}} =\frac {\pi_0\mu(\widehat{\mathcal I}(\hat y^*_m))}{G(\widehat{\mathcal I}(\hat y^*_m))}.
\end{equation}
Since $\hat{y}^*_m$ satisfies \eqref{eq:ystarequation}, the ratio of the realized mFDR to the nominal level $\alpha$ is:
\begin{equation}\label{eq:alpharatio}
\Gamma_m:=\frac{\alpha_{\text{real}}}{\alpha}=\frac{\pi_0}{\hat\pi_0(c)}\frac{\widehat G(\widehat{\mathcal I}(\hat y^*_m))}{G(\widehat{\mathcal I}(\hat y^*_m))}.
\end{equation}
Equation \eqref{eq:alpharatio} reveals that the asymptotic bias of $\hat{\pi}_0(c)$ relative to $\pi_0$, together with the discrepancy between $\widehat G(\widehat{\mathcal I}(\hat y^*_m))$ and $G(\widehat{\mathcal I}(\hat y^*_m))$, propagates to the realized mFDR, potentially causing $\alpha_{\text{real}}$ to deviate from $\alpha$. 

The following theorem establishes the asymptotic properties of the estimated oracle threshold, the estimated HMD critical region, and the resulting realized mFDR.

\begin{theorem}\label{thm:limitofalpha_real}
Suppose that the conditions of Theorem~\ref{thm:regionconsistency} and Theorem~\ref{thm:hatpi0consistency} hold. Assume further that $\widehat G(\widehat{\mathcal I}(y))$ in \eqref{eq:ystarequation} is defined by either the integral estimator $\widehat G_1(\widehat{\mathcal I}(y))$ or the empirical estimator $\widehat G_2(\widehat{\mathcal I}(y))$. If there exists a unique solution $y_c \in (\pi_0, y_{\max})$ to the equation
\[
\frac{G(\mathcal I(y))}{\mu(\mathcal I(y))} = \frac{\pi_0(c)}{\alpha}, 
\]
where $\pi_0(c) > 0$, then as $m \to \infty$, the following properties hold:
\begin{enumerate}
\item [\rm i)] $\hat y^\ast_m \xrightarrow{p} y_c$; 
\item [\rm ii)] $\mu\big(\widehat{\mathcal I}(\hat y^\ast_m) \triangle \mathcal{I}(y_c)\big) \xrightarrow{p} 0$; 
\item [\rm iii)] $\alpha_{\text{real}} \xrightarrow{p} \alpha \frac{\pi_0}{\pi_0(c)}$.
\end{enumerate}
\end{theorem}

Theorem~\ref{thm:limitofalpha_real} indicates that the asymptotic bias of $\hat{\pi}_0(c)$ in estimating $\pi_0$ induces a corresponding bias in $\hat{y}^*_m$ relative to the true oracle threshold $y^*$. This, in turn, affects the convergence of the HMD critical region and ultimately dictates the limiting behavior of the realized mFDR. Specifically, the realized mFDR is asymptotically controlled at the target level $\alpha$ if and only if $\pi_0 \le \pi_0(c)$. 

Given that $\pi_0(c)$ is monotonically decreasing on $c\in[0, G(W_y)]$, if a lower bound $D_1(W_y)\geq c_L$ is precisely known, then $\pi_0(c_L)\geq \pi_0(D_1(W_y))=\pi_0$, which implies:
$$
\frac{\pi_0}{\pi_0(c)}\leq \frac{\pi_0(c_L)}{\pi_0(c)}.
$$
The term on the right provides an upper bound for the asymptotic amplification of the realized mFDR with $c$ relative to the target level $\alpha$. This bound can be estimated in practice by
$$
\hat\gamma_{\max}(c) = \frac{\hat\pi_0(c_L)}{\hat\pi_0(c)},
$$
which serves as a diagnostic tool for assessing mFDR control. In cases where $c_L$ is unknown, a conservative choice of $c_L=0$ may be employed.

\section{Simulations and Real Data Analysis }

This section begins by outlining the algorithmic implementation of the HMD multiple testing procedure developed in Section 3. To evaluate its empirical performance, we conduct numerical simulations under various designed scenarios, focusing on both FDR control and Average Power (AP). For benchmarking purposes, the Storey method and the adaptive $z$-value-based procedure (Sun and Cai, 2007) are included for comparison. Finally, we apply the HMD procedure to the publicly available {\bf airway} RNA-seq dataset, comparing its results with those obtained via the Storey method and the Sun and Cai method.

\subsection{Algorithm Description and Comparison Benchmarks}

The implementation of the HMD multiple testing procedure, as established in Section~\ref{sec:implementation}, is performed via the following algorithm:

\begin{breakablealgorithm}
\caption{HMD multiple testing via coarse grid and bisection search}\label{alg:nonem_levelset}
\begin{algorithmic}[1]
\Require Generalized $p$-values $P_1,\dots,P_m$, target mFDR level $\alpha$, tuning parameter $c$, tolerance $\varepsilon$.
\State Estimate the marginal density $g(\cdot)$ by a smooth kernel estimator $\hat g(\cdot)$.
\State Define $\widehat{\mathcal W}_y=\{t\in [0,1]: \hat g(t)\le y\}$ and compute $\hat\pi_0(c)$ via \eqref{eq:hatpi0c}.
\State Choose a coarse decreasing grid of candidate levels $\{y_{\max}=y_1>\cdots>y_J=0\}$.
\For{$j=1,\dots,J$}
    \State Construct $\widehat{\mathcal I}(y_j)=\{t\in [0,1]: \hat g(t)\ge y_j\}$ as a union of intervals.
    \State Compute $\mu(\widehat{\mathcal I}(y_j))$ and $\widehat G(\widehat{\mathcal I}(y_j))$.
\EndFor
\State Find two consecutive grid points $y_i$ and $y_{i+1}$ such that
\[
\frac{\widehat G(\widehat{\mathcal I}(y_{i+1}))}{\mu(\widehat{\mathcal I}(y_{i+1}))}<\frac{\hat\pi_0(c)}{\alpha}\leq \frac{\widehat G(\widehat{\mathcal I}(y_i))}{\mu(\widehat{\mathcal I}(y_i))}.
\]
\State Set $y_{\mathrm{L}}\leftarrow y_{i+1}$ and $y_{\mathrm{U}}\leftarrow y_i$.
\While{$y_{\mathrm{U}}-y_{\mathrm{L}}>\varepsilon$}
    \State Set $y_{\mathrm{mid}}\leftarrow (y_{\mathrm{L}}+y_{\mathrm{U}})/2$.
    \State Construct $\widehat{\mathcal I}(y_{\mathrm{mid}})=\{t\in [0,1]: \hat g(t)\ge y_{\mathrm{mid}}\}$.
    \State Compute $\mu(\widehat{\mathcal I}(y_{\mathrm{mid}}))$ and $\widehat G(\widehat{\mathcal I}(y_{\mathrm{mid}}))$.
    \If{$\widehat G(\widehat{\mathcal I}(y_{\mathrm{mid}}))/\mu(\widehat{\mathcal I}(y_{\mathrm{mid}})) \ge \hat\pi_0(c)/\alpha$}
        \State $y_{\mathrm{U}}\leftarrow y_{\mathrm{mid}}$.
    \Else
        \State $y_{\mathrm{L}}\leftarrow y_{\mathrm{mid}}$.
    \EndIf
\EndWhile
\State Set $\hat y^{*}_m\leftarrow y_{\mathrm{U}}$ and construct $\widehat{\mathcal I}(\hat y^{*}_m)$.
\State Reject $H_{0,i}$ when $P_i\in \widehat{\mathcal I}(\hat y^{*}_m)$, for $i=1,\dots,m$.
\end{algorithmic}
\end{breakablealgorithm}

To evaluate the performance of the HMD procedure, we select two representative methods for comparison:

(1) {\bf The Storey Method.} As outlined in Section 1, this is a widely adopted $p$-value-based multiple testing procedure. Its core idea is to improve upon the Benjamini--Hochberg (BH) method by estimating the true null proportion $\pi_0$ to calibrate the significance threshold. While this effectively addresses the conservativeness of the BH method and enhances discovery power, it relies heavily on the assumption that the $p$-value density under the alternative hypothesis is monotonically decreasing. When this density remains non-zero near 1, $\pi_0$ tends to be overestimated. Furthermore, because it employs a one-sided critical region, it fails to reject alternative hypotheses associated with large $p$-values. Both factors can lead to a significant loss of power when the monotonicity assumption is violated. In our simulations and real data analysis, the Storey method is implemented using the R package \textbf{\texttt{qvalue}}.

(2) {\bf The Adaptive $z$-value-based Procedure} (SC method; Sun and Cai, 2007). This procedure is another implementation of the framework described in Proposition \ref{thm:oraclesolution}, and its underlying principles are similar to our HMD approach. However, it operates on $z$-values where $\pi_0$, $f_0(z)$, and $f_1(z)$ are all unknown. Like the HMD procedure, it employs kernel density estimation for the mixture density. It estimates $\pi_0$ and $f_0(z)$ by fitting a normal distribution $N(\mu_0, \sigma_0^2)$ to the ``null'' portion of $z$-values, subsequently determining the critical region based on the likelihood ratio. The HMD procedure differs in that it is constructed based on generalized $p$-values, assuming $f_0(t)$ is known to be the Uniform(0,1) density. This assumption significantly reduces the complexity of determining the critical region via likelihood ratio and is often consistent with practical scenarios. Moreover, the HMD procedure estimates $\pi_0$ using the weak alternative region and the tuning parameter $c$, providing a more natural and flexible approach. For our analysis, the SC method is implemented using the R package provided in \cite{SC2007Oracle} (available at \url{http://stat.wharton.upenn.edu/~lcai/paper/html/FDR.html}).

Notably, when the summary statistics used for testing are i.i.d. with a marginal density as specified in \eqref{eq:mixturedensity}, the FDR of the multiple testing procedure with critical function $\varphi$ is given by:
\begin{align*}
\text{FDR}(\varphi) &= E\left[ \frac{\sum_{i=1}^m \delta_i I(H_{0,i})}{\max(1, \sum_{i=1}^m \delta_i)} \right] 
= \sum_{k=1}^m E\left[ \frac{1}{k}\sum_{i=1}^m \delta_i I(H_{0,i}) \Bigg| \sum_{i=1}^m \delta_i = k \right] \mathbb{P}\left(\sum_{i=1}^m \delta_i = k\right) \\
&= \frac{\pi_0 D_0(\varphi)}{G(\varphi)} [1 - (1 - G(\varphi))^m] = \text{mFDR}(\varphi) [1 - (1 - G(\varphi))^m].
\end{align*}
Correspondingly, the Average Power (AP) is expressed as:
\begin{align*}
\text{AP}(\varphi) &= E\left[ \frac{\sum_{i=1}^m \delta_i I(H_{1,i})}{\max(1, \sum_{i=1}^m I(H_{1,i}))} \right]\\
 &= \sum_{k=1}^m E\left[ \frac{1}{k} \sum_{i=1}^m \delta_i I(H_{1,i}) \Bigg| \sum_{i=1}^m I(H_{1,i}) = k \right] \mathbb{P}\left(\sum_{i=1}^m I(H_{1,i}) = k\right) \\
&= D_1(\varphi) (1 - \pi_0^m) =\text{ mAP}(\varphi) (1 - \pi_0^m).
\end{align*}
As $m \to \infty$, we have $\text{FDR}(\varphi) \to \text{mFDR}(\varphi)$ and $\text{AP}(\varphi) \to \text{mAP}(\varphi)$. Thus, for a large $m$, a procedure that controls mFDR and optimizes mAP effectively controls FDR and optimizes AP. Consequently, for sufficiently large $m$, we evaluate and compare the empirical performance of the three methods in terms of FDR and AP.

\subsection{Simulation Design}

\begin{figure}[htbp]
    \centering
    \begin{subfigure}[b]{0.48\textwidth}
        \centering
        \includegraphics[width=\textwidth]{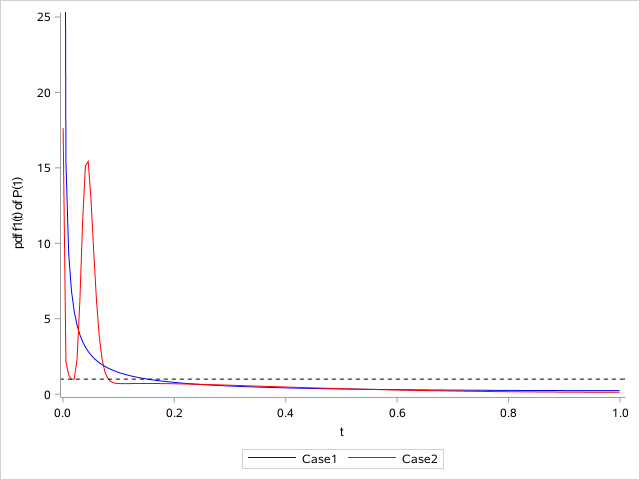}
        \caption{$P^{(1)}_i$ under alternative Case 1-2}
        \label{fig:P1_altpdf}
    \end{subfigure}
    \hfill
    \begin{subfigure}[b]{0.48\textwidth}
        \centering
        \includegraphics[width=\textwidth]{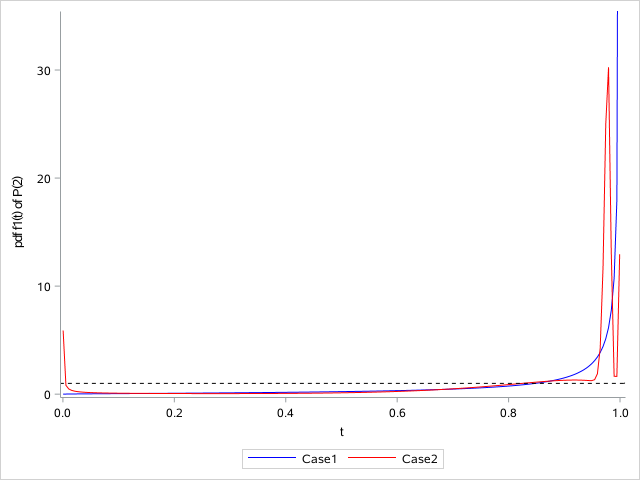}
        \caption{$P^{(2)}_i$ under alternative Case 1-2}
        \label{fig:P2_altpdf}
    \end{subfigure}
    \caption{Alternative Density Functions for $P^{(1)}_i$ and $P^{(2)}_i$ }
    \label{fig:altpdf}
\end{figure}

The simulation study is designed based on the following considerations:
\begin{enumerate}
\item Number of Simultaneous Tests ($m$): We consider two scales for the multiple testing procedure: $m = 2,000$ and $m = 20,000$.
\item Generalized $p$-values ($P_i$) and Their Distributions: Generalized $p$-values are generated from the $z$-statistics $Z_i$ for testing 
\begin{equation}\label{eq:testforsimu}
 H_{0,i}: \mu=0\quad \text{v.s.}\quad H_{1,i}: \mu \neq 0
\end{equation}
in the $N(\mu, 1)$ model, where the alternative hypothesis is two-sided. Two kinds of $p$-values are considered:
\begin{itemize}
	\item $P^{(1)}_i = 2[1 - \Phi(|Z_i|)]$: this is the standard $p$-value for the two-sided alternative;
	\item $P^{(2)}_i = \Phi(Z_i)$: this is a generalized $p$-value. Under the two-sided alternative, it tends to lie near 1 for large positive $\mu$ and near 0 for large negative $\mu$.
\end{itemize}
Clearly, $P^{(j)}_i | H_{0,i} \sim U(0,1)$ for $j=1,2$. Two alternative distributions for $Z_i$ are considered:
\begin{itemize}
	\item Case 1: $Z_i | H_{1,i} \sim 0.3N(1,1) + 0.4N(2,1) + 0.3N(3,1)$;
	\item Case 2: $Z_i | H_{1,i} \sim 0.3N(1,0.5^2) + 0.4N(2,0.1^2) + 0.3N(3,5^2)$.
\end{itemize}
Correspondingly, the alternative density $f_1(t)$ of $P^{(1)}_i | H_{1,i}$ in Case 1 is monotonically decreasing with substantial mass near zero and a sustained right tail. In contrast, in Case 2 it is non-monotonic, having two peaks: one at 0 and the other near 0.045, and decreasing thereafter. The alternative density $f_1(t)$ of $P^{(2)}_i | H_{1,i}$ in Case 1 is monotonically increasing with substantial mass near 1. In Case 2, it has three peaks: one at 0, one near 0.975 and the other at 1. Figure \ref{fig:altpdf} displays the alternative density functions for $P^{(1)}$ and $P^{(2)}$ across Cases 1–2, respectively.
\item Proportion of True Null Hypotheses ($\pi_0$): We considered $\pi_0 \in \{0.2, 0.4, 0.7, 0.8, 0.9\}$, encompassing three common cases where $\pi_0$ is relatively large, as well as two cases where it is relatively small.
\end{enumerate}

We selected a subset of combinations of these factors to serve as scenarios for our simulation study, including: 
\begin{itemize}
\item[1)] For $m=2,000$ and $\pi_0 \in \{0.7, 0.8, 0.9\}$, two alternative distributions (Case 1 and Case 2) are considered for $P^{(1)}_i$ and $P^{(2)}_i$, resulting in a total of 12 scenarios; and
\item[2)] For $m=20,000$, two alternative distributions (Case 1 and Case 2) are considered for $P^{(1)}_i$, and $\pi_0 \in \{0.2, 0.4, 0.7, 0.8, 0.9\}$, resulting in a total of 10 scenarios.
\end{itemize}
For each scenario, we repeatedly generate $N=50$ independent samples by simulation. Each sample consists of $m$ i.i.d. $(Z_i, P^{(1)}_i, P^{(2)}_i, I(H_{0,i}))$ for $i=1,\dots,m$. 

The $p$-value samples are analyzed using the HMD procedure and the Storey method, while the corresponding $z$-statistic samples are analyzed using the SC method. Throughout all analyses, the nominal mFDR or FDR level is fixed at $\alpha = 0.10$. For the HMD procedure, we examine the performance across three or four values of the tuning parameter $c \in \{0.0, 0.2, 0.3, 0.4\}$. All mixture densities $g(t)$ are estimated by the Beta kernel estimator $\hat g_B(t)$ shown in \eqref{eq:beta_kde}, where the bandwidth $h=0.02$ when $m = 2,000$ and $h=0.01$ when $m = 20,000$. All probabilities $G(A)$ are estimated by the empirical estimator $\widehat G_2(A)$ shown in \eqref{eq:hatG_empirical}. Notably, as the R package for the SC method is specifically designed for scenarios with relatively large $\pi_0$, we only apply it to simulation samples where $\pi_0 \in \{0.7, 0.8, 0.9\}$.

For the $n$-th simulation sample in a given scenario, we record the False Discovery Proportion ($\text{FDP}_n$) and Recall ($\text{RC}_n$) for each analysis as follows:
$$
\text{FDP}_n = \frac{\sum_{i=1}^m \delta_i I(H_{0,i})}{\sum_{i=1}^m \delta_i}, \quad \text{RC}_n = \frac{\sum_{i=1}^m \delta_i I(H_{1,i})}{\sum_{i=1}^m I(H_{1,i})},
$$
along with the estimate $\hat{\pi}_{0,n}$. These results are then aggregated across $N$ samples within the same scenario to calculate the means and standard deviations. The means are denoted by
$$
\hat\pi_0=\frac 1N\sum_{n=1}^N \hat\pi_{0,n}, \quad \text{FDP} = \frac{1}{N} \sum_{n=1}^N \text{FDP}_n, \quad \text{and} \quad \text{RC} = \frac{1}{N} \sum_{n=1}^N \text{RC}_n.
$$
FDP and RC serve as the estimators for the realized FDR and AP, respectively.

\subsection{Simulation Results}

\paragraph{1. Results for $m=2,000$ and $P^{(1)}_i$.} The simulation results for $m=2,000$ and $P^{(1)}_i$ under the alternative Case 1 and Case 2 are summarized in Tables \ref{tab:sim_m2k_Case1} and \ref{tab:sim_m2k_Case2}, respectively.

\begin{longtable}{ccccc} 
\caption{Simulation results for $m=2,000$ and $P^{(1)}_i$ under alternative Case 1.}
\label{tab:sim_m2k_Case1}\\
\toprule
Method & $\pi_0$ & $\hat{\pi}_0$ (sd) & RC (sd) & FDP (sd) \\
\midrule
\endfirsthead
\toprule
Method & $\pi_0$ & $\hat{\pi}_0$ (sd) & RC (sd) & FDP (sd) \\
\midrule
\endhead
\midrule
\multicolumn{5}{r}{\textit{Continued on next page}}\\
\endfoot
\bottomrule
\endlastfoot
HMD & & & & \\
$c=0$ & 0.7 & 0.8154 (0.0123) & 0.3704 (0.0231) & 0.0804 (0.0198) \\
 & 0.8 & 0.8764 (0.0130) & 0.2948 (0.0247) & 0.0872 (0.0240) \\
 & 0.9 & 0.9338 (0.0109) & 0.2181 (0.0378) & 0.0905 (0.0501) \\
\addlinespace 
$c=0.2$ & 0.7 & 0.7575 (0.0178) & 0.3825 (0.0250) & 0.0884 (0.0189) \\
 & 0.8 & 0.8371 (0.0196) & 0.3015 (0.0261) & 0.0927 (0.0258) \\
 & 0.9 & 0.9109 (0.0168) & 0.2201 (0.0378) & 0.0921 (0.0513) \\
\addlinespace 
$c=0.4$ & 0.7 & 0.6466 (0.0312) & 0.4100 (0.0269) & 0.1067 (0.0207) \\
 & 0.8 & 0.7607 (0.0366) & 0.3148 (0.0272) & 0.1018 (0.0243) \\
 & 0.9 & 0.8627 (0.0354) & 0.2258 (0.0377) & 0.0968 (0.0518) \\
\textsc{Storey} & & & & \\
 & 0.7 & 0.7671 (0.0261) & 0.3810 (0.0244) & 0.0868 (0.0186) \\
 & 0.8 & 0.8354 (0.0311) & 0.3030 (0.0270) & 0.0931 (0.0254) \\
 & 0.9 & 0.9120 (0.0436) & 0.2215 (0.0383) & 0.0927 (0.0514) \\
SC & & & & \\
 & 0.7 & 0.9398 (0.0115) & 0.1461 (0.0653) & 0.0076 (0.0103) \\
 & 0.8 & 0.9279 (0.0110) & 0.2908 (0.0639) & 0.0436 (0.0251) \\
 & 0.9 & 0.9408 (0.0097) & 0.3216 (0.0501) & 0.1067 (0.0444) \\
\end{longtable}

The $p$-value $P^{(1)}_i$ is derived from the conventional two-sided test in \eqref{eq:testforsimu}. It follows a $U(0,1)$ distribution under the null hypothesis, while its density $f_1(t)$ is monotonically decreasing under the alternative Case 1. This is a typical case most favorable to the Storey method. Based on the simulation results in Table 1, we make the following observations regarding the performance of the HMD procedure across the three scenarios combining $\pi_0 \in \{0.7, 0.8, 0.9\}$ and the alternative Case 1.
\begin{enumerate}
\item[(1)] \emph{General Performance of HMD.} With the tuning parameter $c \in \{0, 0.2, 0.4\}$, the standard deviations (sd) of $\hat{\pi}_{0,n}$, $\text{FDP}_n$, and $\text{RC}_n$ are an order of magnitude smaller than their respective means across all scenarios. This indicates that the FDR and AP achieved by the HMD procedure are stable. When $c \in \{0, 0.2\}$, which are values smaller than the true $D_1(\mathcal{W}_1) \approx 0.329$, the FDP stays below the nominal level of 0.1 in all scenarios. When $c=0.4$, which slightly exceeds $D_1(\mathcal{W}_1)$, the FDP slightly exceeds 0.1 at $\pi_0\in\{0.7, 0.8\}$ and is below 0.1 at $\pi_0=0.9$. In each scenario, RC increases monotonically with $c$.

\item[(2)] \emph{Comparison with the Storey Method.} In the most conservative case ($c=0$), the FDP of HMD is slightly lower than Storey's (by less than 0.01), with a correspondingly smaller RC (by approximately 0.01) across all scenarios. When $c=0.2 < D_1(\mathcal{W}_1)$ (still conservative), the FDP and RC of HMD are very close to those of the Storey method. Notably, at $\pi_0=0.7$, HMD’s RC is slightly higher than Storey’s, while at $\pi_0 \in \{0.8, 0.9\}$, it is slightly lower. At $c=0.4$, HMD becomes more aggressive, yielding an FDP slightly above the level of 0.1 but an RC higher than Storey's across all scenarios.

\item[(3)] \emph{Comparison with the SC Method.} For $\pi_0 \in \{0.7, 0.8\}$, the SC method tends to overestimate $\pi_0$, resulting in an FDP far below 0.1. This over-conservativeness leads to a lower RC compared to both HMD and Storey. However, at $\pi_0=0.9$, the SC method’s RC surpasses both HMD and Storey with its FDP slightly exceeding 0.1.
\end{enumerate}

In summary, in the three scenarios studied here, which are most favorable to the Storey method, the most conservative configuration of HMD performs slightly worse than Storey. However, when information regarding $D_1(\mathcal{W}_1)$ is available, HMD can outperform Storey by appropriately setting $c$. The SC method only yields a superior RC in the scenario with $\pi_0=0.9$, though its FDP exceeds the nominal level.

\begin{longtable}{ccccc} 
\caption{Simulation results for $m=2,000$ and $P^{(1)}_i$ under alternative Case 2.}
\label{tab:sim_m2k_Case2}\\
\toprule
Method & $\pi_0$ & $\hat{\pi}_0$ (sd) & RC (sd) & FDP (sd) \\
\midrule
\endfirsthead
\toprule
Method & $\pi_0$ & $\hat{\pi}_0$ (sd) & RC (sd) & FDP (sd) \\
\midrule
\endhead
\midrule
\multicolumn{5}{r}{\textit{Continued on next page}}\\
\endfoot
\bottomrule
\endlastfoot
HMD & & & & \\
$c=0$ & 0.7 & 0.8099 (0.0088) & 0.2605 (0.0321) & 0.0834 (0.0211) \\
 & 0.8 & 0.8717 (0.0099) & 0.2132 (0.0292) & 0.0863 (0.0265) \\
 & 0.9 & 0.9314 (0.0116) & 0.1835 (0.0237) & 0.0875 (0.0482) \\
\addlinespace 
$c=0.2$ & 0.7 & 0.7528 (0.0118) & 0.2733 (0.0342) & 0.0906 (0.0214) \\
 & 0.8 & 0.8325 (0.0141) & 0.2164 (0.0305) & 0.0899 (0.0268) \\
 & 0.9 & 0.9079 (0.0185) & 0.1842 (0.0237) & 0.0914 (0.0497) \\
\addlinespace 
$c=0.4$ & 0.7 & 0.6468 (0.0182) & 0.3121 (0.0408) & 0.1070 (0.0232) \\
 & 0.8 & 0.7589 (0.0243) & 0.2248 (0.0342) & 0.1001 (0.0280) \\
 & 0.9 & 0.8585 (0.0437) & 0.1859 (0.0238) & 0.0989 (0.0568) \\
\textsc{Storey} & & & & \\
 & 0.7 & 0.7415 (0.0281) & 0.2001 (0.0108) & 0.0884 (0.0245) \\
 & 0.8 & 0.8166 (0.0360) & 0.1912 (0.0149) & 0.0909 (0.0287) \\
 & 0.9 & 0.9037 (0.0432) & 0.1818 (0.0210) & 0.0917 (0.0527) \\
SC & & & & \\
 & 0.7 & 0.8836 (0.0237) & 0.1717 (0.0145) & 0.0295 (0.0322) \\
 & 0.8 & 0.9393 (0.0198) & 0.1736 (0.0170) & 0.0266 (0.0228) \\
 & 0.9 & 0.9779 (0.0107) & 0.1793 (0.0224) & 0.0442 (0.0389) \\
\end{longtable}

Under the alternative Case 2, the density $f_1(t)$ of $P^{(1)}_i$ is non-monotonic, exhibiting peaks at both $t=0$ and near $t=0.05$. When $\pi_0$ is not very close to 1 and $\alpha$ is not very small, the oracle critical region $\mathcal{I}(y^*)$ is no longer a single interval $[0, p^*]$ but a union of two disjoint intervals. Since $f_1(t)$ decreases monotonically after the second peak, the Storey method remains applicable but is not necessarily optimal. From the results in Table 2 for the three scenarios combining $\pi_0 \in \{0.7, 0.8, 0.9\}$ and the alternative Case 2, we observe:
\begin{enumerate}
\item[(1)] \emph{General Performance of HMD.} For $c \in \{0, 0.2, 0.4\}$, the ratio of the standard deviation to the mean for each metric is similar to that in Table 1, confirming the stability of HMD in these scenarios. When $c \in \{0, 0.2\} < D_1(\mathcal{W}_1) \approx 0.355$, the FDP stays below 0.1; when $c=0.4 > D_1(\mathcal{W}_1)$, it slightly exceeds 0.1. Again, RC increases with $c$.

\item[(2)] \emph{Comparison with the Storey Method.} In each scenario, even the most conservative HMD ($c=0$) yields a slightly lower FDP than Storey (by $<0.01$), but a higher RC than Storey. The power advantage of HMD becomes more pronounced as $\pi_0$ decreases.

\item[(3)] \emph{Comparison with the SC Method.} In all scenarios, the SC method is overly conservative, with an FDP far below 0.1 and an RC lower than that of the most conservative HMD ($c=0$), even lower than that of the Storey method.
\end{enumerate}

In summary, in the three scenarios studied here, which are unfavorable to the Storey method, even the most conservative HMD provides superior RC compared to both the Storey and the SC method.

\paragraph{2. Results for $m=20,000$ and $P^{(1)}_i$.} We now examine the performance of the HMD procedure in the context of large-scale multiple testing, where $m=20,000$. The results for $P^{(1)}_i$ under the alternative Case 1 and Case 2 are presented in Tables \ref{tab:sim_m20k_Case1} and \ref{tab:sim_m20k_Case2}. Two scenarios with $\pi_0 \in \{0.2, 0.4\}$ are added to show the suitability of HMD in cases with a smaller $\pi_0$. Additionally, $c=0.3$ is included to examine the method's behavior when the tuning parameter $c$ approaches the true $D_1(\mathcal{W}_1)$.

\begin{longtable}{ccccc} 
\caption{Simulation results for $m=20,000$ and $P^{(1)}_i$ under alternative Case 1.}
\label{tab:sim_m20k_Case1}\\
\toprule
Method & $\pi_0$ & $\hat{\pi}_0$ (sd) & RC (sd) & FDP (sd) \\
\midrule
\endfirsthead
\toprule
Method & $\pi_0$ & $\hat{\pi}_0$ (sd) & RC (sd) & FDP (sd) \\
\midrule
\endhead
\midrule
\multicolumn{5}{r}{\textit{Continued on next page}}\\
\endfoot
\bottomrule
\endlastfoot
HMD & & & & \\
$c=0.0$ & 0.2 & 0.5121 (0.0033) & 0.6062 (0.0048) & 0.0386 (0.0019) \\
 & 0.4 & 0.6336 (0.0037) & 0.5190 (0.0057) & 0.0635 (0.0033) \\
 & 0.7 & 0.8175 (0.0050) & 0.3674 (0.0084) & 0.0867 (0.0061) \\
 & 0.8 & 0.8764 (0.0046) & 0.3039 (0.0093) & 0.0919 (0.0088) \\
 & 0.9 & 0.9384 (0.0039) & 0.2154 (0.0099) & 0.0941 (0.0125) \\
\addlinespace
$c=0.2$ & 0.2 & 0.3611 (0.0048) & 0.6778 (0.0059) & 0.0549 (0.0024) \\
 & 0.4 & 0.5202 (0.0055) & 0.5573 (0.0055) & 0.0772 (0.0037) \\
 & 0.7 & 0.7612 (0.0073) & 0.3785 (0.0086) & 0.0932 (0.0058) \\
 & 0.8 & 0.8379 (0.0069) & 0.3103 (0.0091) & 0.0962 (0.0087) \\
 & 0.9 & 0.9192 (0.0062) & 0.2180 (0.0098) & 0.0963 (0.0128) \\
\addlinespace
$c=0.3$ & 0.2 & 0.2441 (0.0063) & 0.7625 (0.0087) & 0.0813 (0.0033) \\
 & 0.4 & 0.4323 (0.0071) & 0.5953 (0.0061) & 0.0927 (0.0044) \\
 & 0.7 & 0.7175 (0.0094) & 0.3884 (0.0088) & 0.0990 (0.0063) \\
 & 0.8 & 0.8079 (0.0089) & 0.3158 (0.0091) & 0.1003 (0.0086) \\
 & 0.9 & 0.9042 (0.0084) & 0.2199 (0.0098) & 0.0976 (0.0127) \\
\addlinespace
$c=0.4$ & 0.2 & 0.0747 (0.0088) & 1.0000 (0.0000) & 0.2000 (0.0000) \\
 & 0.4 & 0.3050 (0.0099) & 0.6717 (0.0100) & 0.1312 (0.0074) \\
 & 0.7 & 0.6544 (0.0129) & 0.4041 (0.0093) & 0.1088 (0.0068) \\
 & 0.8 & 0.7644 (0.0125) & 0.3239 (0.0088) & 0.1056 (0.0086) \\
 & 0.9 & 0.8824 (0.0127) & 0.2228 (0.0102) & 0.1001 (0.0132) \\
\addlinespace
\textsc{Storey} & & & & \\
 & 0.2 & 0.3943 (0.0106) & 0.6594 (0.0069) & 0.0503 (0.0023) \\
 & 0.4 & 0.5446 (0.0103) & 0.5482 (0.0061) & 0.0738 (0.0040) \\
 & 0.7 & 0.7765 (0.0120) & 0.3755 (0.0082) & 0.0915 (0.0059) \\
 & 0.8 & 0.8464 (0.0108) & 0.3090 (0.0088) & 0.0955 (0.0090) \\
 & 0.9 & 0.9185 (0.0097) & 0.2181 (0.0096) & 0.0968 (0.0128) \\
\textsc{SC} & & & & \\
 & 0.7 & 0.8555 (0.0083) & 0.3698 (0.0284) & 0.0457 (0.0083) \\
 & 0.8 & 0.8470 (0.0150) & 0.4712 (0.0284) & 0.1370 (0.0186) \\
 & 0.9 & 0.9071 (0.0079) & 0.3526 (0.0256) & 0.1417 (0.0225) \\
\end{longtable}

\begin{longtable}{ccccc} 
\caption{Simulation results for $m=20,000$ and $P^{(1)}_i$ under alternative Case 2.}
\label{tab:sim_m20k_Case2}\\
\toprule
Method & $\pi_0$ & $\hat{\pi}_0$(sd) & RC (sd) & FDP (sd) \\
\midrule
\endfirsthead
\toprule
Method & $\pi_0$ & $\hat{\pi}_0$(sd) & RC (sd) & FDP (sd) \\
\midrule
\endhead
\midrule
\multicolumn{5}{r}{\textit{Continued on next page}}\\
\endfoot
\bottomrule
\endlastfoot
HMD & & & & \\
$c=0.0$ & 0.2 & 0.4981 (0.0023) & 0.6733 (0.0027) & 0.0397 (0.0018) \\
 & 0.4 & 0.6232 (0.0025) & 0.6232 (0.0033) & 0.0643 (0.0030) \\
 & 0.7 & 0.8116 (0.0027) & 0.3556 (0.0114) & 0.0871 (0.0055) \\
 & 0.8 & 0.8738 (0.0029) & 0.2482 (0.0095) & 0.0937 (0.0100) \\
 & 0.9 & 0.9362 (0.0031) & 0.1920 (0.0070) & 0.0942 (0.0143) \\
\addlinespace
$c=0.2$ & 0.2 & 0.3521 (0.0031) & 0.7157 (0.0039) & 0.0563 (0.0022) \\
 & 0.4 & 0.5135 (0.0033) & 0.6435 (0.0041) & 0.0732 (0.0041) \\
 & 0.7 & 0.7568 (0.0036) & 0.3820 (0.0119) & 0.0933 (0.0062) \\
 & 0.8 & 0.8370 (0.0039) & 0.2547 (0.0097) & 0.0975 (0.0098) \\
 & 0.9 & 0.9174 (0.0046) & 0.1928 (0.0070) & 0.0955 (0.0147) \\
\addlinespace
$c=0.3$ & 0.2 & 0.2418 (0.0037) & 0.7915 (0.0065) & 0.0823 (0.0028) \\
 & 0.4 & 0.4307 (0.0040) & 0.6661 (0.0032) & 0.0928 (0.0040) \\
 & 0.7 & 0.7154 (0.0044) & 0.4050 (0.0129) & 0.0984 (0.0069) \\
 & 0.8 & 0.8092 (0.0048) & 0.2603 (0.0102) & 0.1012 (0.0097) \\
 & 0.9 & 0.9031 (0.0060) & 0.1934 (0.0070) & 0.0970 (0.0144) \\
\addlinespace
$c=0.4$ & 0.2 & 0.0858 (0.0045) & 1.0000 (0.0000) & 0.2000 (0.0000) \\
 & 0.4 & 0.3137 (0.0043) & 0.7026 (0.0047) & 0.1283 (0.0043) \\
 & 0.7 & 0.6556 (0.0048) & 0.4440 (0.0111) & 0.1077 (0.0070) \\
 & 0.8 & 0.7714 (0.0060) & 0.2698 (0.0119) & 0.1047 (0.0093) \\
 & 0.9 & 0.8830 (0.0110) & 0.1936 (0.0082) & 0.1030 (0.0127) \\
\addlinespace
\textsc{Storey} & & & & \\
 & 0.2 & 0.3112 (0.0108) & 0.7367 (0.0078) & 0.0637 (0.0033) \\
 & 0.4 & 0.4839 (0.0105) & 0.6563 (0.0034) & 0.0828 (0.0041) \\
 & 0.7 & 0.7461 (0.0133) & 0.1990 (0.0045) & 0.0947 (0.0091) \\
 & 0.8 & 0.8281 (0.0123) & 0.1907 (0.0041) & 0.0966 (0.0107) \\
 & 0.9 & 0.9096 (0.0108) & 0.1827 (0.0047) & 0.0973 (0.0144) \\
\textsc{SC} & & & & \\
 & 0.7 & 0.7945 (0.0155) & 0.1758 (0.0046) & 0.0139 (0.0032) \\
 & 0.8 & 0.9375 (0.0129) & 0.1804 (0.0058) & 0.0204 (0.0059) \\
 & 0.9 & 0.9869 (0.0015) & 0.1812 (0.0058) & 0.0430 (0.0099) \\
\end{longtable}

As can be seen from Tables 3 and 4:
\begin{enumerate}
\item[(1)] \emph{Evidence of Convergence for HMD.} By comparing the performance of HMD in the six scenarios formed by combining $m=20,000$ and $\pi_0 \in \{0.7, 0.8, 0.9\}$ with the Case 1 and Case 2 alternatives (Tables 3 and 4) against its performance in the corresponding scenarios with $m=2,000$ (Tables 1 and 2), we observe that: the differences in $\hat{\pi}_0$, Recall (RC), and FDP for each corresponding scenario rarely exceed 0.01. Furthermore, the standard deviations of all metrics in the large-scale setting are approximately one-third of their counterparts in the smaller-scale setting. These phenomena are consistent with the theoretical property that the estimators of $\pi_0$, FDR, and AP in the HMD procedure converge as $m$ increases.

\item[(2)] \emph{FDP and RC of HMD.} When $m=20,000$, both the FDP and RC of HMD increase monotonically with $c$ in every scenario, whereas $\hat{\pi}_0$ decreases with $c$. When $c < D_1(\mathcal{W}_1)$, the FDP across all scenarios rarely exceeds the nominal level of 0.1. Conversely, when $c = 0.4 > D_1(\mathcal{W}_1)$, the FDP consistently exceeds the 0.1 nominal threshold. These behaviors perfectly mirror the findings obtained when $m = 2,000$.

\item[(3)] \emph{Comparison with the Storey Method.} The five scenarios in Table 3 are all favorable to the Storey method. Under the most conservative configuration of HMD ($c=0$), its $\hat{\pi}_0$ is consistently larger than Storey’s, and its RC is smaller than that of Storey. When $c=0.3$, which is closest to but does not exceed $D_1(\mathcal{W}_1)$, HMD achieves a larger RC than Storey across all scenarios. A similar pattern is observed in the two scenarios in Table 4 corresponding to $\pi_0 \in \{0.2, 0.4\}$, which also favor the Storey method (where the oracle critical region takes the form of $[0, p^*]$). However, the three scenarios in Table 4 corresponding to $\pi_0 \in \{0.7, 0.8, 0.9\}$ are no longer favorable to the Storey method (since the oracle critical region takes the form of $[0, p_1] \cup [p_2, p_3]$). In these settings, even the most conservative HMD ($c=0$) yields an RC superior to Storey's.

\item[(4)] \emph{Comparison with the SC Method.} Under the three scenarios of the Case 1 alternative (Table 3), when $\pi_0=0.7$, the SC method keeps the FDP below 0.1, and its RC is larger than HMD's at $c=0$ but smaller than HMD's at $c=0.2$. However, when $\pi_0 \in \{0.8, 0.9\}$, the FDP of the SC method exceeds 0.1, exhibiting a clear lack of control. This outcome differs from the pattern observed when $m=2,000$, suggesting the instability of the SC method as $m$ increases. Under the three scenarios of the Case 2 alternative (Table 4), the SC method's FDP values remain far below 0.1, indicating that it is overly conservative, which in turn leads to a deflated RC that falls below even the most conservative HMD ($c=0$). This observation is consistent with the results when $m=2,000$.
\end{enumerate}

\begin{figure}[H]
    \centering
    \includegraphics[width=0.9\linewidth]{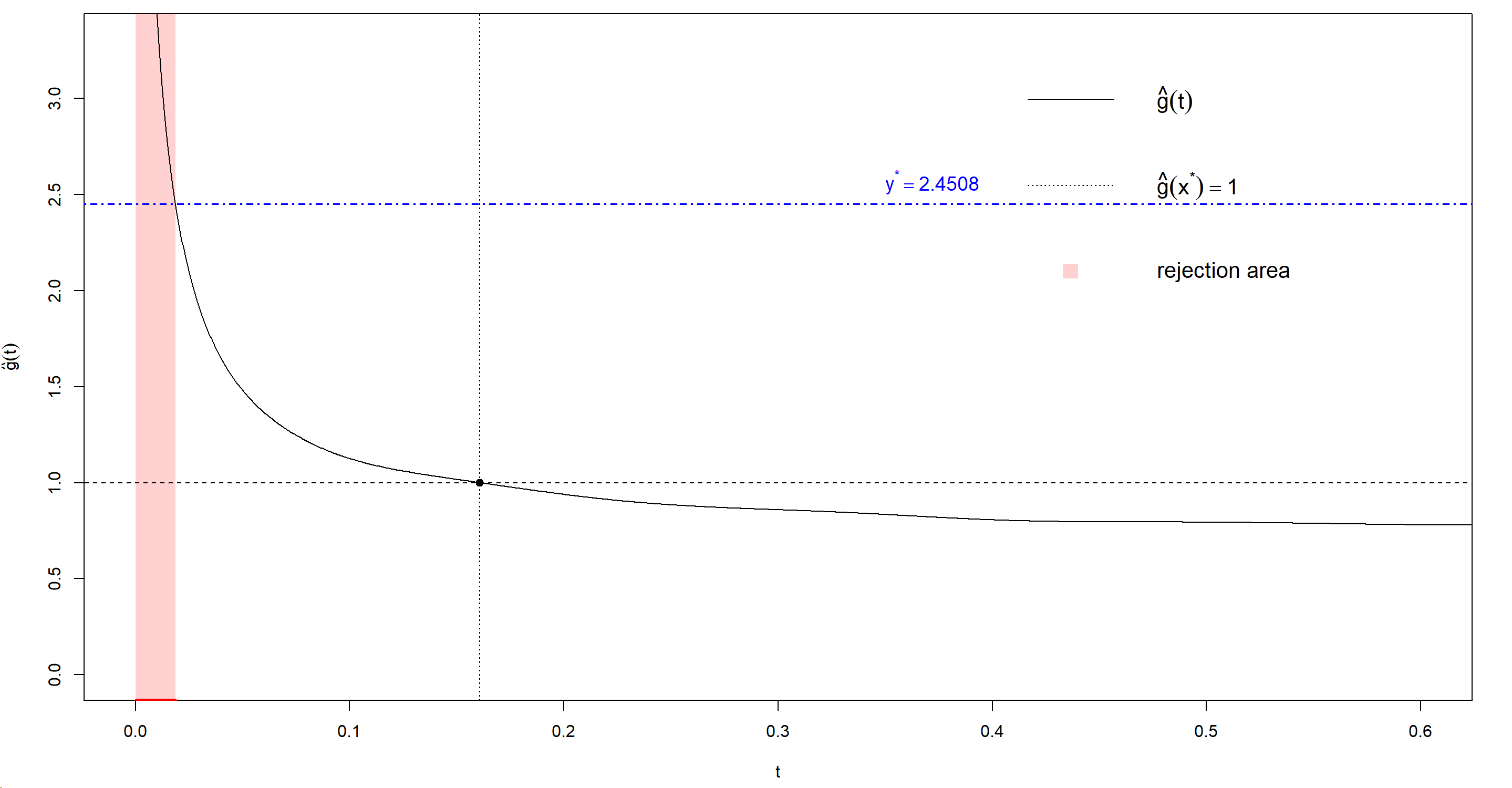}
    \caption{Beta-kernel density estimate $\hat{g}(t)$ for $P^{(1)}_i$ under the scenario with $m=20,000, \pi_0 = 0.7$ and alternative Case 1. Also displayed are the weak alternative region $\widehat{\mathcal W}_1$ and the HMD critical region $\widehat{\mathcal I}(\hat y^\ast_m)$ at $c=0.3$.}
    \label{fig:HMDCR_P1Case1}
\end{figure}

In Figure \ref{fig:HMDCR_P1Case1}, we plot the Beta-kernel mixture density estimate $\hat{g}(t)$, the estimated weak alternative region $\widehat{\mathcal W}_1$, and the estimated HMD critical region $\widehat{\mathcal I}(\hat y^\ast_m)$ at $c=0.3$ under the scenario with $m=20,000$, $\pi_0=0.7$, and the Case 1 alternative. As illustrated in the figure, $\hat{g}(t)$ is monotonically decreasing, which perfectly mirrors the shape of the alternative density $f_1(t)$ shown in Figure \ref{fig:P1_altpdf}. Furthermore, the resulting critical region $\widehat{\mathcal I}(\hat y^\ast_m)$ takes the form of a single interval $[0, p^*]$, which is consistent with the oracle HMD critical region.

\begin{figure}[H]
    \centering
    \includegraphics[width=0.9\linewidth]{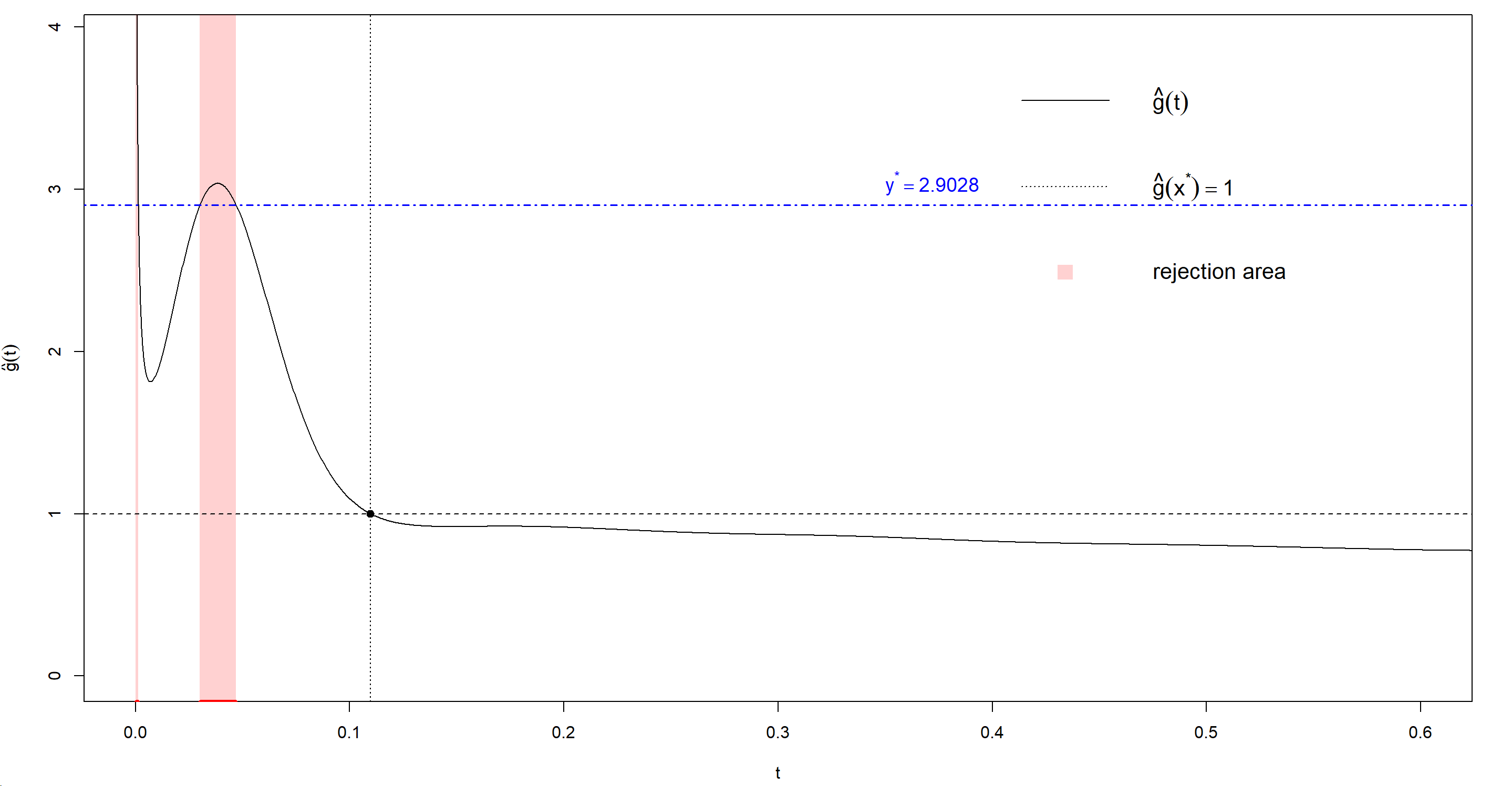}
    \caption{Beta-kernel density estimate $\hat g(t)$ for $P^{(1)}_i$ under the scenario with $m=20,000, \pi_0 = 0.7$ and alternative Case 2. Also displayed are the weak alternative region $\widehat{\mathcal W}_1$ and the HMD critical region $\widehat{\mathcal I}(\hat y^\ast_m)$ at $c=0.3$.}
    \label{fig:HMDCR_P1Case2}
\end{figure}

For comparison, the corresponding plot under the scenario with $m=20,000$, $\pi_0=0.7$, and the Case 2 alternative is presented in Figure \ref{fig:HMDCR_P1Case2}. It can be observed from the figure that $\hat{g}(t)$ exhibits two distinct peaks—one at $t=0$ and another around $t=0.045$—and decreases monotonically after the second peak, aligning with the shape of the Case 2 alternative density in Figure \ref{fig:P1_altpdf}. Accordingly, the estimated critical region $\widehat{\mathcal I}(\hat y^\ast_m)$ is given by a union of two disjoint intervals in the form of $[0, p_1] \cup [p_2, p_3]$, which also perfectly matches the oracle critical HMD region. 

Note that in Figures \ref{fig:HMDCR_P1Case1} and \ref{fig:HMDCR_P1Case2}, to visually highlight the estimated critical region $\widehat{\mathcal I}(\hat y^\ast_m)$, we have restricted the plot range to $t \in [0, 0.6]$. For $t \in (0.6, 1]$, both density estimates $\hat{g}(t)$ vary very smoothly with a slight downward trend. In both figures, the estimated weak alternative region $\widehat{\mathcal W}_1$ is given by the interval $[x^*, 1]$.

\paragraph{3. Results for $m=2,000$ and $P^{(2)}_i$.} For the two-sided test in \eqref{eq:testforsimu}, $P^{(2)}_i = \Phi(Z_i)$ is not a proper $p$-value; its conditional probability under both Case 1 and Case 2 alternatives is primarily concentrated around 1 rather than 0. In this situation, on the one hand, choosing a $\lambda$ to estimate $\pi_0$ via \eqref{eq:pi0_lambda} becomes completely inappropriate; on the other hand, a critical region of the form $[0, p^*]$ is also unreasonable. As a result, the Storey method fails completely under these circumstances. In contrast, the HMD procedure remains unaffected by the shape of the alternative density and remains fully applicable in these scenarios.

The simulation results obtained by applying the HMD and Storey methods to analyze $P^{(2)}_i$ with $m=2,000$ under Case 1 and Case 2 alternatives are summarized in Table \ref{tab:sim_m2k_P2}. As shown in the table, the Storey method yields an RC of 0 under Case 1, rendering it entirely ineffective; under Case 2, its RC never exceeds 0.04. Compared with the results in Table \ref{tab:sim_m2k_Case1} for Case 1, the RC of HMD applied to $P^{(2)}_i$ is consistently larger than its corresponding RC when applied to $P^{(1)}_i$, demonstrating superior power. Conversely, compared with the results in Table \ref{tab:sim_m2k_Case2} for Case 2, the RC of HMD applied to $P^{(2)}_i$ is consistently smaller than its counterpart for $P^{(1)}_i$, indicating lower power. For the same multiple testing problem, the HMD method yields varying performance when using different $p$-values or generalized $p$-values, primarily due to the differences in their respective likelihood ratios. Under Case 1, the alternative distribution of $P^{(2)}_i$ is more concentrated than that of $P^{(1)}_i$, thereby leading to higher testing power; conversely, for Case 2, the situation is exactly the opposite.

Since the SC method directly analyzes $z$-values rather than $p$-values, its corresponding empirical results are identical to those already presented in Tables \ref{tab:sim_m2k_Case1} and \ref{tab:sim_m2k_Case2}. A comparison reveals that under Case 1, even the most conservative implementation of the HMD method significantly outperforms the SC method. However, under Case 2, the SC method exhibits a clear advantage over HMD.

\begin{longtable}{ccccc} 
\caption{Simulation results for $m=2,000$ and $P^{(2)}_i$ under alternative Case 1-2.}
\label{tab:sim_m2k_P2}\\
\toprule
Method & $\pi_0$ & $\hat{\pi}_0$(sd) & RC (sd) & FDP (sd) \\
\midrule
\endfirsthead
\toprule
Method & $\pi_0$ & $\hat{\pi}_0$(sd) & RC (sd) & FDP (sd) \\
\midrule
\endhead
\midrule
\multicolumn{5}{r}{\textit{Continued on next page}}\\
\endfoot
\bottomrule
\endlastfoot
Case 1 & & & & \\ 
HMD $c=0$ & 0.7 & 0.7807 (0.0117) & 0.4882 (0.0211) & 0.0877 (0.0156) \\
 & 0.8 & 0.8503 (0.0152) & 0.4015 (0.0298) & 0.0940 (0.0248) \\
 & 0.9 & 0.9213 (0.0144) & 0.3002 (0.0383) & 0.0875 (0.0355) \\
\addlinespace 
$c=0.2$ & 0.7 & 0.7121 (0.0177) & 0.5064 (0.0219) & 0.0961 (0.0167) \\
 & 0.8 & 0.8023 (0.0238) & 0.4108 (0.0307) & 0.1005 (0.0249) \\
 & 0.9 & 0.8935 (0.0238) & 0.3040 (0.0385) & 0.0907 (0.0364) \\
\addlinespace 
$c=0.4$ & 0.7 & 0.5811 (0.0336) & 0.5443 (0.0240) & 0.1155 (0.0195) \\
 & 0.8 & 0.7083 (0.0476) & 0.4356 (0.0312) & 0.1159 (0.0281) \\
 & 0.9 & 0.8325 (0.0606) & 0.3154 (0.0418) & 0.0986 (0.0361) \\
\textsc{Storey} & & & & \\
 & 0.7 & 1.0000 (0.0000) & 0.0000 (0.0000) & 0.0800 (0.2740) \\
 & 0.8 & 1.0000 (0.0000) & 0.0000 (0.0000) & 0.0200 (0.1414) \\
 & 0.9 & 0.9999 (0.0006) & 0.0000 (0.0000) & 0.0400 (0.1979) \\
\midrule
Case 2 & & & & \\
HMD $c=0$ & 0.7 & 0.7757 (0.0147) & 0.1636 (0.0105) & 0.0882 (0.0303) \\
 & 0.8 & 0.8466 (0.0180) & 0.1539 (0.0120) & 0.0896 (0.0371) \\
 & 0.9 & 0.9197 (0.0132) & 0.1509 (0.0202) & 0.0827 (0.0534) \\
\addlinespace 
$c=0.2$ & 0.7 & 0.7045 (0.0229) & 0.1648 (0.0109) & 0.0968 (0.0296) \\
 & 0.8 & 0.7966 (0.0289) & 0.1543 (0.0119) & 0.0965 (0.0371) \\
 & 0.9 & 0.8915 (0.0209) & 0.1510 (0.0203) & 0.0855 (0.0553) \\
\addlinespace 
$c=0.4$ & 0.7 & 0.5668 (0.0442) & 0.1774 (0.0628) & 0.1207 (0.0317) \\
 & 0.8 & 0.6970 (0.0598) & 0.1556 (0.0122) & 0.1124 (0.0419) \\
 & 0.9 & 0.8314 (0.0448) & 0.1515 (0.0205) & 0.0940 (0.0553) \\
\textsc{Storey} & & & & \\
 & 0.7 & 1.0000 (0.0000) & 0.0350 (0.0076) & 0.0680 (0.0463) \\
 & 0.8 & 0.9998 (0.0013) & 0.0363 (0.0098) & 0.0740 (0.0603) \\
 & 0.9 & 0.9995 (0.0019) & 0.0301 (0.0130) & 0.0829 (0.1127) \\
\end{longtable}

\subsection{Real data analysis}

In this section, we apply the HMD procedure to the publicly available airway RNA-seq dataset and compare its performance with the Storey and Sun and Cai (SC) methods.

\paragraph{Dataset.} The dataset is obtained from the Bioconductor R package \textbf{\texttt{airway}} (Love et al., 2014), which contains gene expression measurements from human airway smooth muscle cells under dexamethasone-treated and untreated control conditions. This dataset has been widely adopted as a benchmark for differential expression analysis and multiple testing methodologies.

Differential expression analysis for each gene was conducted using the \textbf{\texttt{DESeq2}} R package, which models RNA-seq read counts via a negative binomial distribution and performs Wald tests. Genes with zero counts across all samples were removed prior to analysis to ensure numerical stability. For each remaining gene, the null hypothesis of no differential expression between treated and untreated conditions was tested using the signed Wald statistic $Z_i$. We consider two types of $p$-values for the HMD procedure and Storey method: 
\begin{itemize}
\item[(1)] the two-sided $p$-value $P^{(1)}_i=2[1-\Phi(|Z_i|)]$ derived from \textbf{\texttt{DESeq2}}; and
\item[(2)] the right-tailed $p$-value $P^{(2)}_i=1-\Phi(Z_i)$.
\end{itemize}
After excluding genes with missing data, a total of $m=33,469$ triples of valid $(Z_i, P^{(1)}_i, P^{(2)}_i)$ were obtained. The objective of multiple testing is to identify genes that are significantly differentially expressed among these $m$ candidates.

\paragraph{Methods and results.} We apply the HMD procedure (with tuning parameter $c \in \{0, 0.1, 0.2, 0.3\}$) and the Storey method based on $P^{(1)}_i$ and $P^{(2)}_i$, respectively, and apply the SC method based on $Z_i$. The nominal FDR level is set to $\alpha=0.1$ for all analyses. In the HMD procedure, the mixture density $g(t)$ is estimated using the Beta-kernel density estimator with a bandwidth of $h=0.01$, the weak alternative region is specified as $\mathcal{W}_1$, and all mixture probabilities $G(A)$ are estimated via the empirical estimator $\widehat{G}_2(A)$ defined in \eqref{eq:hatG_empirical}. The testing results are summarized in Table \ref{tab:testairway}. Furthermore, for the HMD procedure, we calculate $\hat{\gamma}_{\max}(c) = \hat{\pi}_0(0) / \hat{\pi}_0(c)$ for $c>0$. This ratio can be used to roughly assess the potential inflation of the realized mFDR caused by the tuning parameter $c$.

\begin{longtable}{cccccc}
\caption{Multiple testing results for the airway RNA-seq dataset. The nominal FDR level is $\alpha=0.1$, and the total number of hypotheses is $m=33,469$.}
\label{tab:testairway}\\
\toprule
Statistics & Method & $c$ & $\hat\pi_0$ & Rejections & $\hat\gamma_{\max}$ \\
\midrule
\endfirsthead
\toprule
Statistics & Method & $c$ & $\hat\pi_0$ & Rejections & $\hat\gamma_{\max}$ \\
\midrule
\endhead
\midrule
\multicolumn{6}{r}{\small Continued on next page} \\
\endfoot
\bottomrule
\endlastfoot
$P^{(1)}_i$ & HMD & 0.0 & 0.6498 & 6244 & -\\
 & & 0.1 & 0.5901 & 6333 & 1.1013\\
 & & 0.2 & 0.5057 & 7368 & 1.2849 \\
 & & 0.3 & 0.3777 & 7928 & 1.7206 \\
 & \textsc{Storey} & - & 0.8987 & 4227 & - \\
\midrule
$P^{(2)}_i$ & HMD & 0.0 & 0.6549 & 7124 & -\\
 & & 0.1 & 0.5918 & 7226 & 1.1066\\
 & & 0.2 & 0.5005 & 7490 & 1.3085\\
 & & 0.3 & 0.3566 & 8088 & 1.8367\\
 & \textsc{Storey} & - & 0.8795 & 2379 & - \\
\midrule
$Z_i$ & SC & - & 0.6854 & 11681 & - \\
\end{longtable}

\begin{figure}[H]
\centering
\includegraphics[width=0.9\linewidth]{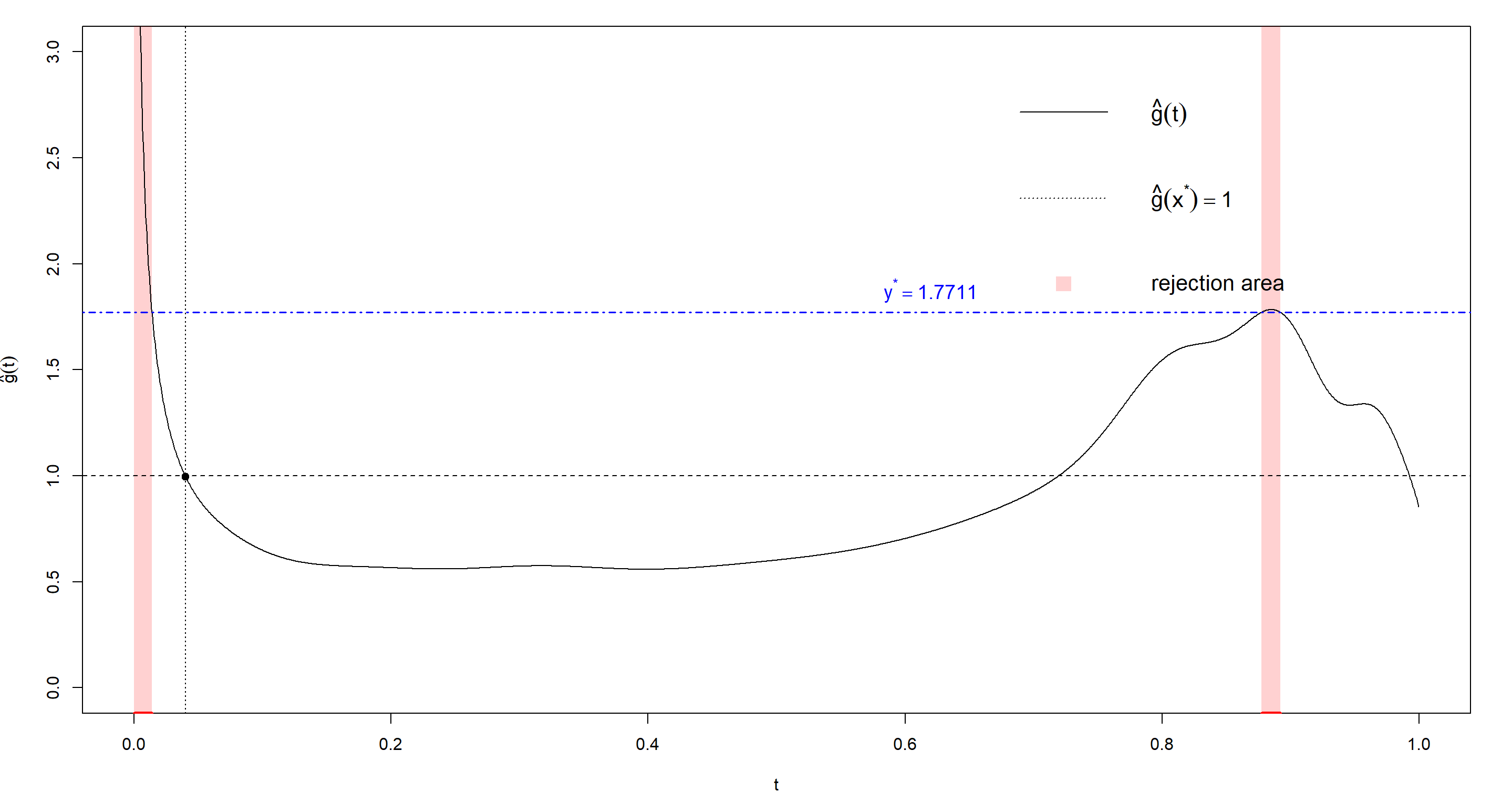}
\caption{Beta-kernel density estimate $\hat{g}(t)$ of the two-sided $p$-values for the airway RNA-seq dataset, along with the estimated weak alternative region $\widehat{\mathcal W}_1$ and the HMD critical region $\widehat{\mathcal I}(\hat y^\ast_m)$ at $c=0$.}
\label{fig:testairway_P(twosided)}
\end{figure}

\begin{figure}[H]
\centering
\includegraphics[width=0.9\linewidth]{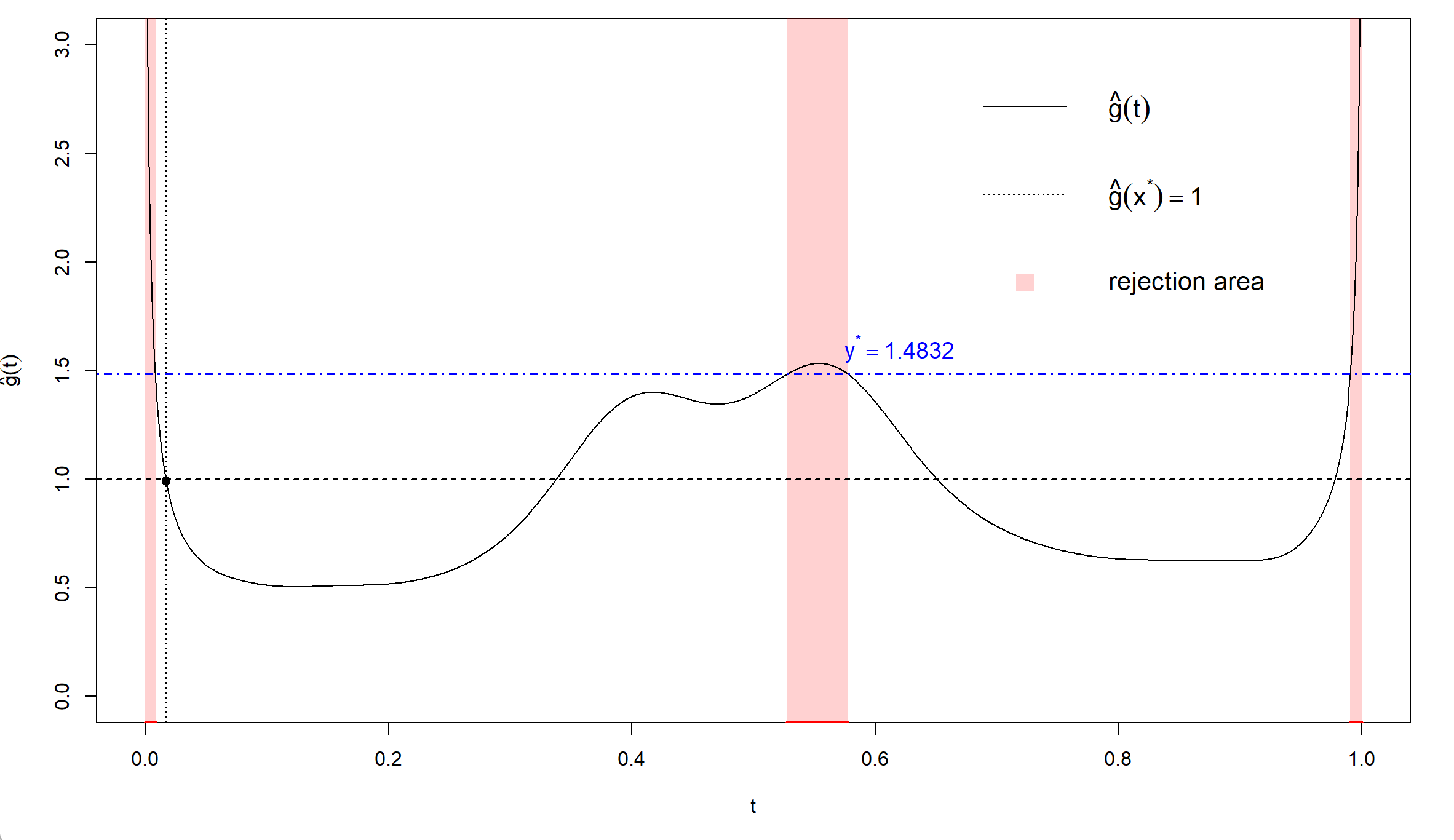}
\caption{Beta-kernel density estimate $\hat{g}(t)$ of the right-tailed $p$-values for the airway RNA-seq dataset, along with the estimated weak alternative region $\widehat{\mathcal W}_1$ and the HMD critical region $\widehat{\mathcal I}(\hat y^\ast_m)$ at $c=0.3$.}
\label{fig:testairway_P(righttailed)}
\end{figure}

The kernel density estimate of the mixture density for the two-sided $p$-values $P^{(1)}_i$, the estimated weak alternative region $\widehat{\mathcal W}_1$, and the estimated HMD critical region $\widehat{\mathcal I}(\hat y^\ast_m)$ at $c=0$ are displayed in Figure \ref{fig:testairway_P(twosided)}. The respective plots for the right-tailed $p$-values $P^{(2)}_i$ are presented in Figure \ref{fig:testairway_P(righttailed)}, where the tuning parameter is configured at $c=0.3$.

\paragraph{Analysis and interpretation of results.}
As illustrated in Figure \ref{fig:testairway_P(twosided)}, $\min\hat{g}(t)\approx 0.57$ for $P^{(1)}_i$, and as shown in Figure \ref{fig:testairway_P(righttailed)}, $\min\hat{g}(t)\approx 0.51$ for $P^{(2)}_i$. If the marginal densities of both $p$-values adhere to the mixture model \eqref{eq:pvaluemixture}, then according to the analysis in Section 2.3, $\min(0.51,0.57)=0.51$ serves approximately as an upper bound for $\pi_0$. Combining this with the HMD testing results in Table \ref{tab:testairway}, the estimated proportion $\hat\pi_0(c)$ corresponding to both $p$-values is around 0.5 when the tuning parameter $c$ is set to 0.2. This suggests that when performing multiple testing via the HMD procedure based on these two $p$-values, setting $c \geq 0.2$ is appropriate. Concurrently, using the HMD procedure with $c=0.2$ yields 7,368 rejections based on $P^{(1)}_i$ and 7,490 rejections based on $P^{(2)}_i$, with the latter being slightly higher than the former.

The results in Table \ref{tab:testairway} reveal that the Storey method yields $\hat\pi_0=0.8987$ with 4,227 rejections based on $P^{(1)}_i$, and $\hat\pi_0=0.8795$ with 2,379 rejections based on $P^{(2)}_i$. These $\hat\pi_0$ estimates are substantially larger than those obtained from the HMD method, resulting in more conservative testing outcomes. In Figures \ref{fig:testairway_P(twosided)} and \ref{fig:testairway_P(righttailed)}, both density estimates $\hat{g}(t)$ exhibit a peak near 1, indicating that the Storey method overestimates $\pi_0$ in this case, which is clearly unreasonable. Furthermore, adopting a rejection region in the form of $[0, p^\ast]$ leads to a loss of statistical power, as it fails to incorporate regions far from 0 that possess large likelihood ratios into the critical region. In comparison, the critical region determined by HMD is more justifiable.

Turning to the results of the SC method, both its estimated $\hat\pi_0$ and the number of rejections are noticeably large. Upon investigating the underlying cause, we find that the fitted conditional distribution of the $z$-values under the null hypothesis is $N(0.0831, 0.4892^2)$. The relatively small variance leads to an enlarged rejection region determined by the likelihood ratio. Unlike the HMD method, which assumes that the $p$-values follow a $U(0,1)$ distribution under the null hypothesis, the SC method estimates the null distribution by identifying a ``null zone'' and fitting a normal distribution using the $z$-values within this zone. However, the instability in determining this null zone often introduces substantial volatility into the testing results of the SC method. This lack of stability is also clearly demonstrated by the simulation study results presented in Section 4.3.

\section{Conclusion and Discussion}

In this paper, we have investigated the implementation of the oracle multiple testing procedure established by \citet{SC2007Oracle} based on generalized $p$-values, when both the alternative density and the true null proportion are unknown. By coupling the Neyman--Pearson Lemma with a decomposition argument, we provided an alternative derivation of the oracle procedure and subsequently demonstrated its equivalence to a Highest Mixture Density (HMD) critical region in generalized $p$-value settings. This characterization offers a more intuitive interpretation of the oracle rule and naturally motivates a practical implementation strategy.

To overcome the identifiability challenge inherent in two-component mixture models, we introduced the novel concept of a weak alternative region and a tuning parameter $c$, formulated to encapsulate prior knowledge or a comprehensive assessment regarding the conditional probability that a generalized $p$-value falls within this region under the alternative hypothesis. Leveraging kernel density estimation of the mixture density, we proposed an estimator $\hat\pi_0(c)$ for the null proportion $\pi_0$. And then, by incorporating $\hat\pi_0(c)$, we constructed the estimated HMD critical region at a prescribed nominal mFDR level. Furthermore, we established the asymptotic validity of our proposed procedure, proving that the realized mFDR converges in probability to the nominal level adjusted by the asymptotic bias of the null proportion estimator, specifically $\alpha \pi_0 / \pi_0(c)$.

Extensive simulation studies verified that the proposed HMD method performs competitively across a wide spectrum of alternative distribution structures. In particular, when the alternative density violates the traditional monotonicity assumption, our procedure achieves substantially higher statistical power than the Storey procedure while maintaining valid FDR control. Moreover, even in conventional settings where the alternative density is monotonically decreasing, a well-calibrated tuning parameter $c$ enables our method to outperform the Storey procedure; even under the most conservative choice of $c$, the power loss of our approach compared to Storey's remains quite limited. Compared with the $z$-value-based adaptive procedure of \citet{SC2007Oracle}, our approach exhibits greater empirical stability and successfully avoids the over-conservative behavior frequently encountered under complex alternative distributions. The application to the publicly available airway RNA-seq dataset further illustrated the  practical advantages of our method.

Several issues merit future investigation. First, since the choice of the tuning parameter $c$ within the weak alternative region plays an important role in estimating $\pi_0$, developing data-driven or adaptive selection strategies deserve future study. Second, although kernel density estimation works well within the current framework, alternative nonparametric or semiparametric density estimation techniques may improve finite-sample performance. Third, the current work mainly focuses on independent test statistics; extending the proposed HMD procedure to settings involving dependence structures remains an important topic for future research. Finally, it would also be of interest to investigate whether the HMD framework can be generalized to more complicated multiple testing settings, such as covariate-assisted, weighted, or structured hypothesis testing problems.

\appendix
\section*{Appendix: Proofs}
\setcounter{section}{1}
\renewcommand{\thesection}{\Alph{section}}%

\subsection*{Proof of Lemma \ref{lemma:monotonicity}}
Let $u_1$ and $u_2$ be any two numbers satisfying $0 < u_1 < u_2 < 1$.

1) For $u_1= \int_{\mathscr{T}} \varphi^*_{u_1}(t)f_0(t)dt < \int_{\mathscr{T}} \varphi^*_{u_2}(t)f_0(t)dt=u_2$ to hold, it is necessary that $k_{u_1}> k_{u_2}$, or, $k_{u_1}= k_{u_2}$ and $\gamma_{u_1}<\gamma_{u_2}$. Therefore, $\varphi^*_{u_1}(t)\leq \varphi^*_{u_2}(t)$ for $\forall t\in\mathscr{T}$ and 
$$D_1(\varphi^*_{u_1})=\int_{\mathscr{T}} \varphi^*_{u_1}(t) f_1(t) dt \leq \int_{\mathscr{T}} \varphi^*_{u_2}(t) f_1(t) dt =D_1(\varphi^*_{u_2}).
$$

2) It can be shown that
$$\frac{D_1(\varphi^*_{u_2})}{u_2} - \frac{D_1(\varphi^*_{u_1})}{u_1} = - \frac{u_2 - u_1}{u_1u_2}\left[D_1(\varphi^*_{u_1}) - \frac {u_1}{u_2-u_1}(D_1(\varphi^*_{u_2}) -D_1(\varphi^*_{u_1}) )\right].
$$
By 1) we know, 
$$
\varphi^*_{u_2}(t) - \varphi^*_{u_1}(t) \left\{ \begin{array}{ll} \geq 0, & \text{when } f_1(t)\in [k_{u_2}f_0(t),k_{u_1}f_0(t)],\\ 
=0, &\text{otherwise.} \end{array} \right.
$$
Therefore,
\begin{align*} 
&D_1(\varphi^*_{u_1}) - \frac {u_1}{u_2-u_1}(D_1(\varphi^*_{u_2}) -D_1(\varphi^*_{u_1}) )\\
=&\int_\mathscr{T} \varphi^*_{u_1}(t) f_1(t) dt -  \frac {u_1}{u_2-u_1}{\int_\mathscr{T} [\varphi^*_{u_2}(t)-\varphi^*_{u_1}(t)] f_1(t) dt}\\
\geq &\int_\mathscr{T} \varphi^*_{u_1}(t) k_{u_1}f_0(t) dt - \frac {u_1}{u_2-u_1}{\int_\mathscr{T} [\varphi^*_{u_2}(t)-\varphi^*_{u_1}(t)] k_{u_1} f_0(t) dt}\\
=&k_{u_1}u_1- k_{u_1}u_1 = 0.
\end{align*}
This proves that $D_1(\varphi^*_u)/u$  is non-increasing in $u$. It attains its minimum 1 at $u=1$, and tends to its maximum $\sup_t  f_1(t)/f_0(t)$ when $u\to 0+$. For convenience, we set  $D_1(\varphi^*_0)/0=\infty$.

3) Similarly to 2), it can be shown that
\begin{align*}
  &\frac{1-D_1(\varphi^*_{u_2})}{1-u_2} - \frac{1-D_1(\varphi^*_{u_1})}{1-u_1} \\
=& \frac{u_2 - u_1}{(1-u_1)(1-u_2)}\left[(1-D_1(\varphi^*_{u_1})) - \frac {1-u_1}{u_2-u_1}(D_1(\varphi^*_{u_2}) -D_1(\varphi^*_{u_1}) )\right].
\end{align*}
Since
\begin{align*} 
&(1-D_1(\varphi^*_{u_1})) - \frac {1-u_1}{u_2-u_1}(D_1(\varphi^*_{u_2}) -D_1(\varphi^*_{u_1}) )\\
\leq &[1-\int_\mathscr{T} \varphi^*_{u_1}(t) k_{u_1}f_0(t) dt] - \frac {1-u_1}{u_2-u_1}{\int_\mathscr{T} [\varphi^*_{u_2}(t)-\varphi^*_{u_1}(t)] k_{u_1} f_0(t) dt}\\
=&k_{u_1}(1-u_1)- k_{u_1}(1-u_1) = 0,
\end{align*}
we know that $[1-D_1(\varphi^*_u)]/(1-u)$  is non-increasing in $u$. 
\qed
\vskip0.5cm

\subsection*{Proof of Theorem \ref{thm:regionconsistency} and \ref{thm:hatpi0consistency} }

Throughout the following proofs, we repeatedly refer to
\begin{align*}
\mathcal{I}(y) &=\{t\in[0,1]: g(t)\geq y\} \\
\widehat{\mathcal{I}}(y) &=\{t\in[0,1]: \hat g(t)\geq y\}\\
\mathcal{W}_y &=\{t\in[0,1]: g(t)\leq y\} \\
\widehat{\mathcal W}_y &=\{t\in[0,1]: \hat g(t)\leq y\}
\end{align*}
as defined in Equation \eqref{eq:Iy}, \eqref{eq:hatIy}, \eqref{eq:Wy} and \eqref{eq:hatWy}, respectively. We also frequently make use of the following lemma.

\begin{lemma}\label{lemma:limit_muAyd} Let 
\begin{equation}\label{eq:Ayd}
A_{y,\delta}=\{t\in[0,1]: |g(t)-y|\leq \delta\}.
\end{equation}
Under Assumption A2) in Section~\ref{sec:HMD},  for any $y>\pi_0$, we have
\[\lim_{\delta\downarrow 0}\mu (A_{y,\delta})=0.
\]
\end{lemma}
\begin{proof}
Note that as $\delta$ decreases to 0, the sets $A_{y,\delta}$ form a nested decreasing sequence and
\[
\bigcap_{\delta > 0} A_{y,\delta} = A_{y,0} := \{t \in [0,1] : g(t) = y\}.
\]
By the continuity from above of the Lebesgue measure and Assumption A2) which states that $\mu(A_{y,0})=0$,  the conclusion follows immediately.
\end{proof}

To prove Theorem 3.1, we first prove the following lemma.

\begin{lemma}\label{lemma:symmetricdiff}
Let $\hat g(t)$ be an estimate of the mixture density $g(t)$. If there exists some $\delta>0$ such that $\sup_{t\in[0,1]}|\hat g(t)-g(t)|\leq \delta$, then for any given $y\geq 0$,
$$
\mathcal{W}_y\triangle\widehat{\mathcal W}_y\subset A_{y,\delta}  \quad \text{and}\quad 
\mathcal{I}(y)\triangle\widehat{\mathcal I}(y)\subset  A_{y,\delta},
$$
where $\triangle$ is the symmetric difference operator, that is, $A\triangle B=(A\setminus B)\cup(B\setminus A)$.
\end{lemma}

\begin{proof}
Since $\sup_{t \in [0,1]} |\hat g(t) - g(t)| \le \delta$, we have
\[
g(t) - \delta \le \hat g(t) \le g(t) + \delta, \quad \forall t \in [0,1].
\]
If $t\in \mathcal{W}_y \setminus \widehat{\mathcal W}_y$, that is, $g(t)\leq y$ and $\hat g(t) > y$, then $y - \delta < g(t) \le y$; if  $t\in \widehat{\mathcal W}_y \setminus \mathcal{W}_y $, that is, $g(t)> y$ and $\hat g(t) \leq y$, then $y < g(t) \le y +\delta$. Therefore,
$$
\mathcal{W}_y \triangle \widehat{\mathcal W}_y \subset  \{ t \in [0,1] : |g(t) - y| \le \delta \} = A_{y,\delta}.
$$
By the same token, it can be shown that $\mathcal{I}(y) \triangle \widehat{\mathcal I}(y) \subset A_{y,\delta}$.
\end{proof}

\paragraph{Proof of Theorem \ref{thm:regionconsistency}}
By Lemma~\ref{lemma:limit_muAyd}, for any $y>\pi_0$ and any $\varepsilon>0$, there exists $\delta>0$ such that $\mu (A_{y,\delta})\le \varepsilon$. Consider the event
\[
E_m := \left\{\sup_{t\in[0,1]}|\hat g(t)-g(t)|\le \delta\right\}.
\]
Under Assumption A1) and the specified bandwidth conditions, the uniform consistency of the kernel density estimator (Silverman, 1978; Devroye and Gy\"orfi, 1985) ensures that
\begin{equation}\label{eq:plimitofEm}
\mathbb{P}(E_m)\to 1 \quad \text{as}\quad m\to\infty.
\end{equation}

On the event $E_m$, Lemma~\ref{lemma:symmetricdiff} implies that
\[
\mathcal{W}_y\triangle \widehat{\mathcal W}_y \subset A_{y,\delta}\quad\text{and}\quad
\mathcal{I}(y)\triangle \widehat{\mathcal I}(y) \subset A_{y,\delta}.
\]
These inclusions lead to the following inequalities:
\[
\mu(\mathcal{W}_y\triangle \widehat{\mathcal W}_y)\le\mu (A_{y,\delta})\le \varepsilon \quad\text{and}\quad
\mu(\mathcal{I}(y)\triangle \widehat{\mathcal I}(y) )\le\mu (A_{y,\delta})\le \varepsilon.
\]
Consequently, 
\[
\mathbb{P}\bigl(\mu(\mathcal{W}_y\triangle \widehat{\mathcal W}_y)\leq \varepsilon\bigr)\geq \mathbb{P}(E_m)
 \quad\text{and}\quad
\mathbb{P}\bigl(\mu(\mathcal{I}(y)\triangle \widehat{\mathcal I}(y))\leq \varepsilon\bigr)\geq \mathbb{P}(E_m).
\]
According to \eqref{eq:plimitofEm}, we conclude that $\mu(\mathcal{W}_y\triangle \widehat{\mathcal W}_y)\xrightarrow{p}0$ and $\mu(\mathcal{I}(y)\triangle \widehat{\mathcal I}(y))\xrightarrow{p}0$. \qed

\paragraph{Proof of Theorem \ref{thm:hatpi0consistency}}
We first establish the convergence of the denominator. From the inequality
$$
\bigl|\mu(\widehat{\mathcal W}_y)-\mu({\mathcal W}_y)\bigr| \leq \mu( \widehat{\mathcal W}_y\triangle\mathcal{W}_y)
$$
and the fact that $\mu( \widehat{\mathcal W}_y\triangle\mathcal{W}_y) \xrightarrow{p}0$ for any $y>\pi_0$ by Theorem~\ref{thm:regionconsistency}, it follows immediately that
$$
\mu(\widehat{\mathcal W}_y) \xrightarrow{p} \mu({\mathcal W}_y) \quad\text{as}\quad m\to\infty.
$$

Next, we consider the numerator. Observe that
\begin{align}
\bigl| \widehat{G}(\widehat{\mathcal W}_y) - G({\mathcal W}_y)\bigr| &=\left|\bigl [ \widehat{G}(\widehat{\mathcal W}_y) - \widehat{G}({\mathcal W}_y) \bigr] + \bigl[\widehat{G}({\mathcal W}_y) - G({\mathcal W}_y) \bigr]\right| \nonumber\\
&\leq \widehat{G}(\widehat{\mathcal W}_y\triangle {\mathcal W}_y) +  \bigl| \widehat{G}({\mathcal W}_y) - G({\mathcal W}_y) \bigr|.\label{eq:errorGWy}
\end{align}

Case 1. $\widehat{G}(\widehat{\mathcal W}_y) $ is defined by the integral estimator $\widehat G_1(\widehat{\mathcal W}_y)$. Using the decomposition in \eqref{eq:errorGWy}, we have
\begin{align*}
\bigl| \widehat{G}(\widehat{\mathcal W}_y) - G({\mathcal W}_y)\bigr| &\leq \int_{\widehat{\mathcal W}_y\triangle {\mathcal W}_y} \hat g(t) dt + \int_{{\mathcal W}_y}|\hat g(t) -g(t)| dt\\
&\leq \int_{\widehat{\mathcal W}_y\triangle {\mathcal W}_y} |\hat g(t)-g(t)| dt + \int_{{\mathcal W}_y} |\hat g(t)-g(t)| dt + \int_{\widehat{\mathcal W}_y\triangle{\mathcal W}_y} g(t)dt.
\end{align*}
The uniform consistency of $\hat g(t)$ implies that the first and second terms vanish in probability. The third term vanishes because $\mu(\widehat{\mathcal W}_y\triangle{\mathcal W}_y)\xrightarrow{p}0$ and $G(\cdot)$ is absolutely continuous with respect to $\mu$. Hence,
\[
 \widehat{G}(\widehat{\mathcal W}_y) - G({\mathcal W}_y) \xrightarrow{p} 0.
 \]

Case 2. $\widehat{G}(\widehat{\mathcal W}_y) $ is defined by the empirical estimator $\widehat G_2(\widehat{\mathcal W}_y)$. For any fixed $y$, the Weak Law of Large Number (WLLN) implies that
\[
\widehat{G}({\mathcal W}_y) - G({\mathcal W}_y) \xrightarrow{p} 0 \quad\text{as}\quad m\to\infty.
\]
To show $\widehat{G}(\widehat{\mathcal W}_y\triangle {\mathcal W}_y)\xrightarrow{p} 0$, we leverage the absolute continuity of $G(\cdot)$ with respect to $\mu$. For any $\eta>0$, there exists $\varepsilon>0$ such that $\mu(A)\leq \varepsilon$ implies $G(A)\leq \eta$. By Lemma~\ref{lemma:limit_muAyd}, there exists $\delta>0$ such that $\mu(A_{y,\delta})\leq\varepsilon$ and consequently $G(A_{y,\delta})\leq\eta$. On the event $E_m$ as defined in the proof of Theorem \ref{thm:regionconsistency}, we have $\mathcal{W}_y\triangle \widehat{\mathcal W}_y \subset A_{y,\delta}$, which implies $\widehat{G}(\widehat{\mathcal W}_y\triangle {\mathcal W}_y)\leq \widehat{G}(A_{y,\delta})$. Since $\widehat G(A_{y,\delta})\xrightarrow{p} G(A_{y,\delta})\leq \eta$ and $\mathbb{P}(E_m)\to 1$ as $m\to\infty$, it follows that  $\widehat{G}(\widehat{\mathcal W}_y\triangle {\mathcal W}_y) \xrightarrow{p} 0$. Thus,
\[
 \widehat{G}(\widehat{\mathcal W}_y) - G({\mathcal W}_y) \xrightarrow{p} 0.
\]

 Conclusion: by combining the convergence results for $\mu(\widehat{\mathcal W}_y)$ and $\widehat{G}(\widehat{\mathcal W}_y)$, we obtain
 \[
 \hat\pi_0(c)=\frac{\widehat{G}(\widehat{\mathcal W}_y)-c}{\mu(\widehat{\mathcal W}_y)-c} \xrightarrow{p} \frac{G({\mathcal W}_y)-c}{\mu({\mathcal W}_y)-c}=\pi_0(c).
 \]
\qed

\subsection*{Proof of Theorem \ref{thm:limitofalpha_real} when  $\widehat{G}(\widehat{\mathcal I}(y))=\widehat{G}_1(\widehat{\mathcal I}(y))$}

\paragraph{Proof of part i).} Following the line of reasoning in Lemma 5.10 of \cite{vdV1998Asymptotic}, we establish part i) of the theorem, namely, $\hat y^*_m \xrightarrow{p} y_c$. Firstly, we require the following lemma:

\begin{lemma}[Strict monotonicity of $\text{\ensuremath{\Phi}}(y)$]\label{lemma:strictmonotonicity}
Suppose that the mixture density $g(\cdot)$ satisfies Assumption A1) and A2) with $y_{\max} := \max_{t \in [0,1]} g(t)$, and $\alpha, \pi_0 \in (0,1)$. Define
\[  
\Phi(y) := \frac{G(\mathcal{I}(y))}{\mu(\mathcal{I}(y))} - \frac{\pi_0(c)}{\alpha}, \quad y \in [0,y_{\max}),
\]
where $\pi_0(c)>0$. The following properties hold:
\begin{enumerate}
\item [i)]  $\Phi(y)$ is continuous and strictly increasing in $\operatorname{int}(g([0,1]))=(\pi_0,y_{\max})$, the interior of the image of $g$;
\item [ii)] Suppose there exists a point $y_c \in \operatorname{int}(g([0,1]))$ such that $\Phi(y_c) = 0$. Then, for any $\varepsilon > 0$, if $y_c - \varepsilon \in \operatorname{int}(g([0,1]))$, then $\Phi(y_c - \varepsilon) < 0$; if $y_c + \varepsilon \in \operatorname{int}(g([0,1]))$, then $\Phi(y_c + \varepsilon) > 0$.
\end{enumerate}
\end{lemma}

\begin{proof}
For any $y_1, y_2 \in \operatorname{int}(g([0,1]))$ with $y_1 < y_2$, the open interval $(y_1, y_2)$ is a subset of $\operatorname{int}(g([0,1]))$. By the continuity of $g$, the preimage $g^{-1}((y_1, y_2))$ is a nonempty open subset of $[0,1]$. Consequently, its Lebesgue measure is strictly positive, i.e., $\mu(g^{-1}((y_1, y_2))) > 0$. Similarly, since $y_2\in\operatorname{int}(g([0,1]))$,  we know that $\mu(\mathcal{I}(y_2)) > 0$. 

Note that $\mathcal{I}(y_1)$ can be decomposed into the disjoint union
\[
\mathcal{I}(y_1) = \mathcal{I}(y_2) + g^{-1}([y_1, y_2)).
\]
By the finite additivity of measures, a straightforward algebraic manipulation yields
\[ 
\frac {G(\mathcal{I}(y_2))}{\mu(\mathcal{I}(y_2))} - \frac {G(\mathcal{I}(y_1))}{\mu(\mathcal{I}(y_1))} 
= \left[ \frac {G(\mathcal{I}(y_2))}{\mu(\mathcal{I}(y_2))} - \frac {G(g^{-1}([y_1, y_2)))}{\mu(g^{-1}([y_1, y_2)))} \right]
\cdot \frac{\mu(g^{-1}([y_1, y_2)))}{\mu(\mathcal{I}(y_1))}.
\] 
By definition,  we have $g(t) < y_2$ for any $t \in g^{-1}([y_1, y_2))$ and $g(t) \ge y_2$ for any $t \in \mathcal{I}(y_2)$. It follows that
\[
\frac{G(g^{-1}([y_1, y_2)))}{\mu(g^{-1}([y_1, y_2)))} = \frac{1}{\mu(g^{-1}([y_1, y_2)))}\int_{g^{-1}([y_1, y_2))} g(t) d\mu(t) < y_2
\]
and
\[
 \frac{G(\mathcal{I}(y_2))}{\mu(\mathcal{I}(y_2))} = \frac{1}{\mu(\mathcal{I}(y_2))} \int_{\mathcal{I}(y_2)} g(t) d\mu(t) \geq y_2.
\]
Combining these two inequalities, we immediately obtain
\[
\frac {G(\mathcal{I}(y_1))}{\mu(\mathcal{I}(y_1))} < \frac {G(\mathcal{I}(y_2))}{\mu(\mathcal{I}(y_2))},
\]
which implies $\Phi(y_1) < \Phi(y_2)$. This proves that i) $\Phi(y)$ is strictly increasing in $\operatorname{int}(g([0,1]))$. From Assumption A2), it follows that as $y_2-y_1\to 0$, $\mu(g^{-1}([y_1,y_2)))\to 0$; consequently, the continuity of $\Phi(y)$ for $y\in\operatorname{int}(g([0,1]))$ is evident.

Finally, given that $\Phi(y_c) = 0$, the strict monotonicity directly implies ii), which completes the proof.
\end{proof}

Secondly, we verify the pointwise convergence of the empirical counterpart of $\Phi(y)$, given by
\[
\Phi_m(y) := \frac{\widehat G_1(\widehat{\mathcal I}(y))}{\mu(\widehat{\mathcal I}(y))} - \frac {\hat\pi_0(c)}{\alpha}.
\]

To show the convergence of $\widehat G_1(\widehat{\mathcal I}(y))$ for each fixed $y \in (\pi_0, y_{\max})$, we employ the following decomposition:
\begin{equation}\label{eq:G_decomposition}
\widehat G_1(\widehat{\mathcal I}(y)) - G(\mathcal I(y)) = \left[ \widehat G_1(\widehat{\mathcal I}(y)) - G(\widehat{\mathcal I}(y)) \right] + \left [ G(\widehat{\mathcal I}(y)) - G(\mathcal I(y)) \right ].
\end{equation}
For the second term on the right-hand side of \eqref{eq:G_decomposition}, note that the probability measure $G(\cdot)$ is absolutely continuous with respect to the Lebesgue measure $\mu(\cdot)$. Since $\mu( \widehat{\mathcal I}(y) \triangle \mathcal I(y) ) \xrightarrow{p} 0$ for any $y > \pi_0$ by Theorem \ref{thm:regionconsistency}, the generic measure inequality yields
\[
\left | G(\widehat{\mathcal I}(y)) - G({\mathcal I}(y)) \right| \leq G( \widehat{\mathcal I}(y) \triangle \mathcal I(y) ) \xrightarrow{p} 0.
\]
For the first term on the right-hand side of \eqref{eq:G_decomposition}, a direct integral evaluation implies
\begin{align*}
\left | \widehat G_1(\widehat{\mathcal I}(y)) - G(\widehat{\mathcal I}(y)) \right | &= \left| \int_{\widehat{\mathcal I}(y)} [\hat g(t)-g(t)] d\mu(t) \right|\\ &\le \int_{\widehat{\mathcal I}(y)} |\hat g(t)-g(t)| d\mu(t) \le \|\hat g - g\|_\infty \cdot \mu(\widehat{\mathcal I}(y)).
\end{align*}
By virtue of the uniform consistency of the kernel density estimator, we have $\|\hat g - g\|_\infty = o_p(1)$. Since $\mu(\widehat{\mathcal I}(y)) \le 1$, it immediately follows that
\[
\left | \widehat G_1(\widehat{\mathcal I}(y)) - G(\widehat{\mathcal I}(y)) \right | \xrightarrow{p} 0.
\]

Combining the asymptotic behavior of both terms, we obtain $\widehat G_1(\widehat{\mathcal I}(y)) \xrightarrow{p} G(\mathcal I(y))$. Consequently, together with the consistency results $\widehat\pi_0(c) \xrightarrow{p} \pi_0(c)$ from Theorem \ref{thm:hatpi0consistency} and $\mu(\widehat{\mathcal I}(y)) \xrightarrow{p} \mu(\mathcal{I}(y))$ from Theorem \ref{thm:regionconsistency}, we successfully verify the pointwise convergence
\[
\Phi_m(y) \xrightarrow{p} \Phi(y)
\]
for every fixed $y \in (\pi_0, y_{\max})$.

Thirdly, we verify the strict monotonicity of $\Phi_m(y)$ and establish the consistency of its unique root, namely, $\hat{y}^*_m \xrightarrow{p} y_c$. We assume that the kernel density estimator $\hat{g}(t)$ satisfies Assumptions A1) and A2) with probability approaching one. This condition is readily met by employing standard non-uniform kernels, such as the Beta kernel or the boundary-corrected Gaussian kernel introduced in Section 3.1. Under these assumptions, $\hat{g}(t)$ is continuous on $[0,1]$ and satisfies $\int_{[0,1]} I(\hat{g}(t)=y) d\mu(t) = 0$ for all $y \in \operatorname{int}(\hat{g}([0,1]))$. Given the formulation $\widehat{G}_1(A) = \int_A \hat{g}(t) d\mu(t)$, by replacing $g(t)$ with $\hat g(t)$ and following an argument analogous to the proof of Lemma \ref{lemma:strictmonotonicity}, one can show that the empirical function
\[
\Phi_m(y) = \frac{\widehat{G}_1(\widehat{\mathcal{I}}(y))}{\mu(\widehat{\mathcal{I}}(y))} - \frac{\hat\pi_0(c)}{\alpha}
\]
is continuous and strictly monotonically increasing for $y \in \operatorname{int}(\hat{g}([0,1]))$ with probability approaching one.

Suppose that for the chosen $\alpha$, weak alternative region, and tuning parameter $c$, there exists a unique root $y_c \in \operatorname{int}(g([0,1]))$ such that $\Phi(y_c) = 0$. Then, for any sufficiently small $\varepsilon > 0$ such that $[y_c - \varepsilon, y_c + \varepsilon] \subset \operatorname{int}(g([0,1]))$, the pointwise convergence and strict monotonicity imply that
\[
\mathbb{P}\left(\Phi_m(y_c - \varepsilon) < 0 < \Phi_m(y_c + \varepsilon)\right) \to 1 \quad \text{as } m \to \infty.
\]
By the continuity of $\Phi_m(y)$, this guarantees that a root exists within the neighborhood with probability approaching one; that is,
\[
\mathbb{P}\left(\exists \, \hat y^*_m \in (y_c - \varepsilon, y_c + \varepsilon) \text{ such that } \Phi_m(\hat y^*_m) = 0 \right) \to 1 \quad \text{as } m \to \infty.
\]
Therefore, we immediately obtain $\hat{y}^*_m \xrightarrow{p} y_c$, which establishes part i) of Theorem \ref{thm:limitofalpha_real}.

\paragraph{Proof of part ii).} We next establish the convergence of the estimated HMD region. By Lemma \ref{lemma:limit_muAyd}, for any $y_c > \pi_0$ and any given $\varepsilon > 0$, there exists a $\delta > 0$ such that $\mu(A_{y_c, 2\delta}) \le \varepsilon$. Consider the sequence of events
\[
\tilde E_m := \left\{\|\hat g - g\|_\infty \le \delta \text{ and } |\hat y^*_m - y_c| \le \delta \right\}.
\]
On the event $\tilde E_m$, the symmetric difference between the estimated and true HMD regions satisfies the following geometric inclusions:
\begin{align*}
\widehat{\mathcal I}(\hat y^*_m) \triangle {\mathcal I}(y_c) &= \{t \in [0,1]: \hat g(t) \ge \hat y^*_m, \, g(t) < y_c\} \cup \{t \in [0,1]: \hat g(t) < \hat y^*_m, \, g(t) \ge y_c\} \\
&\subset \{t \in [0,1]: \hat y^*_m - y_c - \delta \le g(t) - y_c \le \hat y^*_m - y_c + \delta \} \\
&\subset \{t \in [0,1]: |g(t) - y_c| \le |\hat y^*_m - y_c| + \delta\} \subset A_{y_c, 2\delta}.
\end{align*}
It follows immediately from the monotonicity of measures that
\[
\mu\left( \widehat{\mathcal I}(\hat y^*_m) \triangle {\mathcal I}(y_c) \right) \le \mu(A_{y_c, 2\delta}) \le \varepsilon.
\]
The uniform consistency of $\hat g(t)$ coupled with the consistency result $\hat y^*_m \xrightarrow{p} y_c$ implies that $\mathbb{P}(\tilde E_m) \to 1$ as $m \to \infty$. Consequently, we obtain
\[
\mu\left( \widehat{\mathcal I}(\hat y^*_m) \triangle {\mathcal I}(y_c) \right) \xrightarrow{p} 0,
\]
which establishes part ii) of Theorem \ref{thm:limitofalpha_real}.

\paragraph{Proof of part iii).} Finally, we establish the convergence of the realized mFDR $\alpha_{\mathrm{real}}$. It follows from part ii) and the absolute continuity of the probability measure $G(\cdot)$ with respect to the Lebesgue measure $\mu(\cdot)$ that
\[
\mu\big(\widehat{\mathcal{I}}(\hat{y}^*_m)\big) \xrightarrow{p} \mu\big(\mathcal{I}(y_c)\big) \quad \text{and} \quad G\big(\widehat{\mathcal{I}}(\hat{y}^*_m)\big) \xrightarrow{p} G\big(\mathcal{I}(y_c)\big).
\]
Combining the definition of $y_c$ and the formulation of the realized mFDR in \eqref{eq:alphareal}, we arrive at
\[
\alpha_{\text{real}} = \frac{\pi_0 \mu\big(\widehat{\mathcal{I}}(\hat{y}^*_m)\big)}{G\big(\widehat{\mathcal{I}}(\hat{y}^*_m)\big)} \xrightarrow{p} \frac{\pi_0 \mu\big(\mathcal{I}(y_c)\big) }{G\big(\mathcal{I}(y_c)\big)} = \alpha \frac{\pi_0}{\pi_0(c)},
\]
which completes the entire proof of the theorem. \qed

\subsection*{Proof of Theorem \ref{thm:limitofalpha_real} when $\widehat{G}(\widehat{\mathcal I}(y))=\widehat{G}_2(\widehat{\mathcal I}(y))$}

\begin{lemma}[A Glivenko--Cantelli Class Generated by Pullbacks of Interval Unions]\label{lem:A1}
Let $g:[0,1]\to\mathbb R$ be a measurable function. Let $\mathscr J$ denote the collection of all intervals in $\mathbb R$, including bounded, unbounded, open, closed, and half-open intervals. Define
\[
\mathscr J^{(2)}:= \bigl\{ J_1\cup J_2:\ J_1,J_2\in\mathscr J \bigr\}
\]
as the class consisting of unions of at most two intervals, and
\[
\mathcal A^{(2)}:= \bigl\{ g^{-1}(J):\ J\in\mathscr J^{(2)} \bigr\}
\]
as the class of pullbacks under $g$. Then the following properties hold:
\begin{enumerate}
\item[i)] $A_{y,\delta}\in\mathcal A^{(2)}$ for all $y\in\mathbb R$ and $\delta\ge 0$.
\item[ii)] $\mathcal I(y)\in\mathcal A^{(2)}$ for all $y\in\mathbb R$.
\item[iii)] $\mathcal I(y_1)\triangle \mathcal I(y_2)\in\mathcal A^{(2)}$ for all $y_1,y_2\in\mathbb R$.
\item[iv)] $A_{y_1,\eta}\triangle A_{y_2,\eta}\in\mathcal A^{(2)}$ for all $y_1,y_2\in\mathbb R$ and $\eta\ge 0$.
\item[v)] $\mathcal A^{(2)}$ has a finite VC dimension and is a Glivenko--Cantelli class.
\end{enumerate}
\end{lemma}

\begin{proof}
We first verify the membership statements i)--iv).

\textit{Proof of i)--iii).} Since
\begin{align*}
A_{y,\delta}&=g^{-1}([\,y-\delta,\ y+\delta\,]),\\
\mathcal I(y)&=g^{-1}([y,\infty)), \quad\text{and}\\
\mathcal I(y_1)\triangle \mathcal I(y_2)&=g^{-1}([y_1,y_2)) \quad\text{for any } y_1\le y_2,
\end{align*}
it is clear that $A_{y,\delta}$, $\mathcal I(y)$, and $\mathcal I(y_1)\triangle \mathcal I(y_2)$ are all members of $\mathcal A^{(2)}$.

\textit{Proof of iv).} For any $y_1,y_2\in\mathbb R$ and $\eta\ge 0$, if the symmetric difference of two intervals
\[
[y_1-\eta,y_1+\eta]\triangle [y_2-\eta,y_2+\eta]
\]
is non-empty, it can always be expressed as either a single interval or a union of two disjoint intervals. Consequently, we have
\[
A_{y_1,\eta}\triangle A_{y_2,\eta}
=
g^{-1}\!\Big([y_1-\eta,y_1+\eta]\triangle [y_2-\eta,y_2+\eta]\Big)
\in \mathcal A^{(2)}.
\]

\textit{Proof of v).} Let $\mathscr J^{(2)}$ denote the class of all subsets of $\mathbb R$ that can be written as a union of at most two intervals. It is a standard fact in VC theory that $\mathscr J^{(2)}$ has a finite VC dimension; in particular, $\mathrm{VC}(\mathscr J^{(2)})\le 4$. Moreover, by the standard permanence properties of VC classes under inverse images, the pullback class $\mathcal A^{(2)}$ also possesses a finite VC dimension. Hence, $\mathcal A^{(2)}$ is a VC class of sets, which implies that $\mathcal A^{(2)}$ is a Glivenko--Cantelli class.
\end{proof}

The following lemma establishes the uniform continuity of the Lebesgue measure of HMD region and the uniform consistency of the estimated HMD regions, serving as an extension of the primary continuity and consistency results.

\begin{lemma}[Uniform Continuity and Uniform Consistency]\label{lem:unifcont}
Suppose that the conditions of Theorem~\ref{thm:regionconsistency} hold. Let $\Theta\subset(\pi_0,y_{\max})$ be a compact set, where $y_{\max}=\max_{t\in[0,1]}g(t)$. Then the following assertions hold:
\begin{enumerate}
\item[i)] $\lim_{\delta\downarrow0}\sup_{y\in\Theta}\mu(A_{y,\delta})=0$, where $A_{y,\delta}$ is defined by \eqref{eq:Ayd}.
\item[ii)] $\sup_{y\in\Theta}\Big|\mu(\widehat{\mathcal I}(y))-\mu(\mathcal I(y))\Big|=o_p(1)$.
\end{enumerate}
\end{lemma}

\begin{proof}
By Assumption A2), we have $\mu\big(\{t\in[0,1]:g(t)=y\}\big)=0$ for every $y>\pi_0$, which implies that $\mu(\mathcal I(y))$ is continuous on $(\pi_0,\infty)$. Since $\Theta$ is compact, $\mu(\mathcal I(y))$ is uniformly continuous on any compact interval containing $\Theta$. Therefore,
\[
\omega(r):=\sup_{x,z\in\Theta,\ |x-z|\le r}|\mu(\mathcal I(x))-\mu(\mathcal I(z))|\to0 \quad\text{as } r\downarrow0.
\]
For every $y\in\Theta$, the measure of the boundary neighborhood set satisfies
\[
\mu(A_{y,\delta})=\mu(\mathcal I(y-\delta))-\mu(\mathcal I(y+\delta))\le\omega(2\delta),
\]
where, for a sufficiently small $\delta>0$, the compact interval supporting the uniform continuity of $\mu(\mathcal I(y))$ contains the closed neighborhood $[y-\delta,y+\delta]$ uniformly for all $y\in\Theta$. Taking the supremum over $\Theta$ yields
\[
\sup_{y\in\Theta}\mu(A_{y,\delta})\le\omega(2\delta)\to0 \quad\text{as } \delta\downarrow0.
\]
This completes the proof of assertion i).

By Lemma~\ref{lemma:symmetricdiff}, the estimated and true HMD regions satisfy the structural inclusion
\[
\widehat{\mathcal I}(y)\triangle\mathcal I(y)\subset A_{y,\Delta_m} \quad\text{for all } y>\pi_0,
\]
where $\Delta_m:=\|\hat g-g\|_\infty$. Utilizing the generic measure inequality, we obtain
\begin{equation}\label{eq:supmuIdiff}
\sup_{y\in\Theta}|\mu(\widehat{\mathcal I}(y))-\mu(\mathcal I(y))|
\le\sup_{y\in\Theta}\mu(\widehat{\mathcal I}(y)\triangle\mathcal I(y))
\le\sup_{y\in\Theta}\mu(A_{y,\Delta_m}).
\end{equation}
The conditions of Theorem~\ref{thm:regionconsistency} ensure the uniform consistency of the kernel density estimator $\hat g(t)$, which implies $\Delta_m=o_p(1)$. Combining this with assertion i), the final term in \eqref{eq:supmuIdiff} is $o_p(1)$, which completes the proof of assertion ii).
\end{proof}

\begin{lemma}[Local Consistency under Asymptotic Monotonicity]\label{lem:localconsistency}
Let $\Theta\subset(\pi_0,y_{\max})$ be a compact interval containing $y_0$ in its interior. Let $\Psi_m:\Theta\to\mathbb R$ be a sequence of random functions and $\Psi:\Theta\to\mathbb R$ be a fixed deterministic function. Suppose that for every fixed $y\in\Theta$, $\Psi_m(y)\xrightarrow{p}\Psi(y)$. Let $\hat y_m^*$ be a sequence of random elements such that
\[
\mathbb P(\hat y_m^*\in\Theta)\to1 \quad\text{and}\quad \Psi_m(\hat y_m^*)\xrightarrow{p}0 \quad\text{as } m\to\infty.
\]
Assume that $\Psi(y_0)=0$ and $\Psi$ is strictly increasing in a neighborhood of $y_0$. Assume moreover that $\Psi_m$ is asymptotically nondecreasing on $\Theta$ in the following sense: for every sufficiently small $\varepsilon>0$ with $[y_0-\varepsilon,y_0+\varepsilon]\subset\Theta$ and every $\eta>0$,
\[
\mathbb P\left(\sup_{y\in\Theta,\, y\le y_0-\varepsilon}\bigl\{\Psi_m(y)-\Psi_m(y_0-\varepsilon)\bigr\}>\eta\right)\to0,
\]
and
\[
\mathbb P\left(\sup_{y\in\Theta,\, y\ge y_0+\varepsilon}\bigl\{\Psi_m(y_0+\varepsilon)-\Psi_m(y)\bigr\}>\eta\right)\to0.
\]
Then, it holds that $\hat y_m^*\xrightarrow{p}y_0$.
\end{lemma}

\begin{proof}
Fix a sufficiently small $\varepsilon>0$ such that $[y_0-\varepsilon,y_0+\varepsilon]\subset\Theta$ and $\Psi$ is strictly increasing on $[y_0-\varepsilon,y_0+\varepsilon]$. Since $\Psi(y_0)=0$, strict monotonicity implies
\[
\Psi(y_0-\varepsilon)<\Psi(y_0)=0<\Psi(y_0+\varepsilon).
\]
Choose $\eta>0$ such that $2\eta<\min\bigl\{-\Psi(y_0-\varepsilon),\Psi(y_0+\varepsilon)\bigr\}$. Then, by the pointwise convergence of $\Psi_m$, we have
\[
\mathbb P\left(\Psi_m(y_0-\varepsilon)<-\eta\right)\to1 \quad\text{and}\quad \mathbb P\left(\Psi_m(y_0+\varepsilon)>\eta\right)\to1.
\]

We first control the left tail. Define the event
\[
A_m^-:=\{\Psi_m(y_0-\varepsilon)<-\eta\}\cap\left\{\sup_{y\in\Theta,\, y\le y_0-\varepsilon}\bigl\{\Psi_m(y)-\Psi_m(y_0-\varepsilon)\bigr\}\le\eta/2\right\}.
\]
By the preceding convergence and the asymptotic monotonicity assumption, $\mathbb P(A_m^-)\to1$. On the event $A_m^-\cap\{\hat y_m^*\in\Theta\}\cap\{\hat y_m^*\le y_0-\varepsilon\}$, we have
\[
\Psi_m(\hat y_m^*)\le\Psi_m(y_0-\varepsilon)+\eta/2<-\eta/2.
\]
Therefore, it follows that
\[
\mathbb P(\hat y_m^*\le y_0-\varepsilon)\le\mathbb P\bigl(\Psi_m(\hat y_m^*)<-\eta/2\bigr)+\mathbb P\bigl((A_m^-)^c\bigr)+\mathbb P(\hat y_m^*\notin\Theta).
\]
Since $\Psi_m(\hat y_m^*)=o_p(1)$, $\mathbb P((A_m^-)^c)\to0$, and $\mathbb P(\hat y_m^*\notin\Theta)\to0$, we obtain $\mathbb P(\hat y_m^*\le y_0-\varepsilon)\to0$.

Similarly, for the right tail, we define the event
\[
A_m^+:=\{\Psi_m(y_0+\varepsilon)>\eta\}\cap\left\{\sup_{y\in\Theta,\, y\ge y_0+\varepsilon}\bigl\{\Psi_m(y_0+\varepsilon)-\Psi_m(y)\bigr\}\le\eta/2\right\}.
\]
By analogous reasoning, $\mathbb P(A_m^+)\to1$. On the event $A_m^+\cap\{\hat y_m^*\in\Theta\}\cap\{\hat y_m^*\ge y_0+\varepsilon\}$, we have
\[
\Psi_m(\hat y_m^*)\ge\Psi_m(y_0+\varepsilon)-\eta/2>\eta/2.
\]
Hence, we have
\[
\mathbb P(\hat y_m^*\ge y_0+\varepsilon)\le\mathbb P\bigl(\Psi_m(\hat y_m^*)>\eta/2\bigr)+\mathbb P\bigl((A_m^+)^c\bigr)+\mathbb P(\hat y_m^*\notin\Theta)\to0.
\]
Combining these two tail bounds yields
\[
\mathbb P\bigl(|\hat y_m^*-y_0|\ge\varepsilon\bigr)\le\mathbb P(\hat y_m^*\le y_0-\varepsilon)+\mathbb P(\hat y_m^*\ge y_0+\varepsilon)\to0.
\]
Since $\varepsilon>0$ can be chosen arbitrarily small, we conclude that $\hat y_m^*\xrightarrow{p}y_0$.
\end{proof}

\paragraph{Proof of part i) of Theorem \ref{thm:limitofalpha_real} when $\widehat{G}(\widehat{\mathcal I}(y))=\widehat{G}_2(\widehat{\mathcal I}(y))$.}
Let $\Theta\subset(\pi_0,y_{\max})$ be a compact neighborhood of $y_c$ such that $\inf_{y\in\Theta}\mu(\mathcal I(y))>0$. Define
\[
\Psi_m(y):=\frac{\widehat G_2(\widehat{\mathcal I}(y))}{\mu(\widehat{\mathcal I}(y))}-\frac{\hat\pi_0(c)}{\alpha}
\quad\text{and}\quad
\Psi(y):=\frac{G(\mathcal I(y))}{\mu(\mathcal I(y))}-\frac{\pi_0(c)}{\alpha},
\]
where $\widehat G_2(A):=\frac1m\sum_{i=1}^m I(P_i\in A)$ represents the empirical estimator. By Lemma~\ref{lem:unifcont}, we have $\sup_{y\in\Theta}\Big|\mu(\widehat{\mathcal I}(y))-\mu(\mathcal I(y))\Big|=o_p(1)$. Since $\inf_{y\in\Theta}\mu(\mathcal I(y))>0$, it follows that
\begin{equation}\label{eq:infmuhatI}
\mathbb P\Big(\inf_{y\in\Theta}\mu(\widehat{\mathcal I}(y))>0\Big)\to1 \quad\text{as } m\to\infty.
\end{equation}

By employing an algebraic decomposition for every $y\in\Theta$, we observe
\begin{equation}\label{eq:G2decomp}
\Big|\widehat G_2(\widehat{\mathcal I}(y))-G(\mathcal I(y))\Big|
\le\Big|\widehat G_2(\mathcal I(y))-G(\mathcal I(y))\Big|
+\widehat G_2\bigl(\widehat{\mathcal I}(y)\triangle\mathcal I(y)\bigr).
\end{equation}
By Lemma~\ref{lem:A1}, the class $\mathcal A_1:=\{\mathcal I(y):y\in\Theta\}$ is a Glivenko--Cantelli class. Therefore, the first term converges uniformly:
\[
\sup_{y\in\Theta}\Big|\widehat G_2(\mathcal I(y))-G(\mathcal I(y))\Big|=o_p(1).
\]

Next, consider the convergence of the second term in \eqref{eq:G2decomp}. According to Lemma~\ref{lemma:symmetricdiff}, for every $y\in\Theta$, we have $\widehat{\mathcal I}(y)\triangle\mathcal I(y)\subset A_{y,\Delta_m}$, where $\Delta_m=\|\hat g-g\|_\infty$. Hence, for any fixed $\delta>0$, on the event $\{\Delta_m\le\delta\}$, it holds that
\[
\sup_{y\in\Theta}\widehat G_2\bigl(\widehat{\mathcal I}(y)\triangle\mathcal I(y)\bigr)\le\sup_{y\in\Theta}\widehat G_2(A_{y,\delta}).
\]
By Lemma~\ref{lem:A1}, for each fixed $\delta>0$, the class $\mathcal A_{2,\delta}:=\{A_{y,\delta}:y\in\Theta\}$ is also Glivenko--Cantelli. Thus,
\[
\sup_{y\in\Theta}\Big|\widehat G_2(A_{y,\delta})-G(A_{y,\delta})\Big|=o_p(1).
\]
Moreover, by the uniform continuity established in Lemma~\ref{lem:unifcont}, we have
\[
\lim_{\delta\downarrow0}\sup_{y\in\Theta}G(A_{y,\delta})=0.
\]
Since the uniform consistency of the kernel density estimator guarantees $\Delta_m=o_p(1)$, we obtain
\[
\sup_{y\in\Theta}\widehat G_2\bigl(\widehat{\mathcal I}(y)\triangle\mathcal I(y)\bigr)=o_p(1).
\]
Consequently, it follows that
\[
\sup_{y\in\Theta}\Big|\widehat G_2(\widehat{\mathcal I}(y))-G(\mathcal I(y))\Big|=o_p(1).
\]

Combining the uniform consistency from Lemma~\ref{lem:unifcont} with the positive lower bound \eqref{eq:infmuhatI}, we obtain the uniform convergence of the ratio:
\[
\sup_{y\in\Theta}\left|\frac{\widehat G_2(\widehat{\mathcal I}(y))}{\mu(\widehat{\mathcal I}(y))}-\frac{G(\mathcal I(y))}{\mu(\mathcal I(y))}\right|=o_p(1).
\]
Furthermore, by virtue of the consistency result $\hat\pi_0(c)\xrightarrow{p}\pi_0(c)$ from Theorem~\ref{thm:hatpi0consistency}, we arrive at the uniform convergence of the objective functions:
\[
\sup_{y\in\Theta}|\Psi_m(y)-\Psi(y)|=o_p(1).
\]

We next verify the asymptotic monotonicity condition. Fix an arbitrary point $a\in\Theta$. For any $y\le a$ with $y\in\Theta$, since the deterministic function $\Psi$ is nondecreasing, we have $\Psi(y)-\Psi(a)\le0$. Therefore,
\begin{align*}
\Psi_m(y)-\Psi_m(a)
&=\{\Psi_m(y)-\Psi(y)\}+\{\Psi(y)-\Psi(a)\}+\{\Psi(a)-\Psi_m(a)\}\\
&\le2\sup_{u\in\Theta}|\Psi_m(u)-\Psi(u)|.
\end{align*}
Taking the supremum yields
\[
\sup_{y\in\Theta,\, y\le a}\{\Psi_m(y)-\Psi_m(a)\}_+\le2\sup_{u\in\Theta}|\Psi_m(u)-\Psi(u)|=o_p(1).
\]
Setting $a=y_c-\varepsilon$ establishes the left-side asymptotic monotonicity. By an analogous argument, for any $y\ge a$ with $y\in\Theta$, we have $\Psi(a)-\Psi(y)\le0$, which implies
\[
\Psi_m(a)-\Psi_m(y)\le2\sup_{u\in\Theta}|\Psi_m(u)-\Psi(u)|.
\]
Setting $a=y_c+\varepsilon$ establishes the right-side asymptotic monotonicity.

By Lemma~\ref{lemma:strictmonotonicity}, the function $\Psi$ is strictly increasing in a neighborhood of $y_c$. Hence, applying Lemma~\ref{lem:localconsistency}, the consistency result $\hat y_m^*\xrightarrow{p}y_c$ follows immediately. \qed

Note that the proof for \textit{(ii)} \textit{(iii)} is exactly the same as Proof of Theorem~\ref{thm:limitofalpha_real} when $\widehat{G}(\widehat{\mathcal I}(y))=\widehat{G}_1(\widehat{\mathcal I}(y))$.

\begin{remark}[On the Choice of the Compact Set]
In Lemma~\ref{lem:localconsistency}, we assume the existence of a compact interval $\Theta$ such that $\mathbb P(\hat y_m^*\in\Theta)\to1$. We now explain why such a compact interval can be chosen in the present first-crossing construction.

Assume that the nontrivial solution satisfies $y_c\in(\pi_0,y_{\max})$. Choose $a\in(\pi_0,y_c)$, and pick $\varepsilon_0>0$ sufficiently small such that $y_c+\varepsilon_0<y_{\max}$. Since $\Psi$ is strictly increasing in a neighborhood of $y_c$ and $\Psi(y_c)=0$, there exists a constant $b>0$ such that $\Psi(y_c+\varepsilon_0)>b$. By the pointwise convergence of $\Psi_m$, we have $\Psi_m(y_c+\varepsilon_0)\xrightarrow{p}\Psi(y_c+\varepsilon_0)$, which implies
\[
\mathbb P\left\{\Psi_m(y_c+\varepsilon_0)>\frac b2\right\}\to1.
\]

Now, define $\hat y_m^*$ as the first empirical crossing obtained by searching upward from the lower endpoint $a$:
\[
\hat y_m^*=\inf\{y\in[a,\hat y_{\max}]:\Psi_m(y)\ge0\},
\]
up to a numerical tolerance tending to zero. Since $\|\hat g-g\|_\infty=o_p(1)$, the point $y_c+\varepsilon_0$ belongs to the empirical search range with probability approaching one. Therefore, on the event $\Psi_m(y_c+\varepsilon_0)>b/2$, the upward search must cross zero no later than $y_c+\varepsilon_0$. Consequently, we have $\mathbb P\{\hat y_m^*\le y_c+\varepsilon_0\}\to1$. Moreover, by construction, $\hat y_m^*\ge a$ whenever the first crossing is well-defined, which yields
\[
\mathbb P\{\hat y_m^*\in[a,y_c+\varepsilon_0]\}\to1.
\]

Thus, we may formally define the compact interval as $\Theta:=[a,y_c+\varepsilon_0]$. This interval is compact, contains $y_c$ in its interior, and satisfies $\Theta\subset(\pi_0,y_{\max})$. Furthermore, since $\mathcal I(y)$ is a decreasing function of $y$, we have
\[
\inf_{y\in\Theta}\mu(\mathcal I(y))\ge\mu(\mathcal I(y_c+\varepsilon_0)).
\]
Because $y_c+\varepsilon_0<y_{\max}$ and $g(\cdot)$ is continuous, the set $\mathcal I(y_c+\varepsilon_0)$ possesses a strictly positive Lebesgue measure, ensuring $\inf_{y\in\Theta}\mu(\mathcal I(y))>0$. Hence, the compact-localization condition in Lemma~\ref{lem:localconsistency} and the positive denominator condition for $\Psi_m(y)$ are satisfied simultaneously.
\end{remark}


\end{document}